\documentclass[11pt,a4paper]{article}
\usepackage{jheppub}
\usepackage{booktabs,placeins}
\renewcommand\afterProceedingsSpace{\vskip18pt}
\renewcommand\afterTitleSpace{\vskip18pt}
\renewcommand\afterRuleSpace{\vskip18pt}
\renewcommand\afterAuthorSpace{\vskip5pt}
\renewcommand\afterAffiliationSpace{\vskip3pt}
\renewcommand\afterEmailSpace{\vskip18pt}
\renewcommand\afterAbstractSpace{\vskip14pt}
\renewcommand\afterKeywordsSpace{\vskip14pt}
\newcommand{\dd}{\mathrm{d}}
\newcommand{\cA}{\mathcal A}
\newcommand{\cO}{\mathcal O}
\newcommand{\T}{T^{1,1}}
\newcommand{\tr}{\mathop{\rm Tr}}
\newcommand{\im}{\mathop{\rm Im}}
\newcommand{\re}{\mathop{\rm Re}}
\title{Instabilities of charged black holes on the conifold}
\author{Alex Buchel}
\affiliation{Department of Physics and Astronomy, University of Western Ontario,\\
London, Ontario N6A 5B7, Canada}
\emailAdd{abuchel@uwo.ca}
\abstract{We study the classical stability of spherical Reissner--Nordstr\"om black holes on the conifold, dual to the large-$N$ Klebanov--Witten theory on $S^3$.
As the black hole mass decreases at fixed $R$-charge, localization of the horizon on $T^{1,1}$ precedes both flavor-singlet superconductivity and baryonic charge clumping.
At small nonzero charge, a spin-two localization instability develops over a finite mass interval.
The black hole subsequently regains stability against the localization modes studied here before a scalar instability associated with a chiral primary of dimension $\Delta=3/2$ sets in.
Above a critical charge, all the spin-two modes studied here are stable, and the first onset we find is scalar localization.
At fixed ratio of the $R$-charge to the central charge, the first classical instability always occurs parametrically above the temperature scale of near-extremal quantum corrections.}
\hypersetup{pdftitle={Instabilities of charged black holes on the conifold},pdfauthor={Alex Buchel}}
\begin{document}
\setlength{\emergencystretch}{1em}
\maketitle
\clearpage
\section{Introduction}\label{sec:intro}

An extremal Reissner--Nordstr\"om (RN) black hole in anti-de Sitter space has a horizon of finite area. In a holographic dual~\cite{Maldacena,AGMOO}, the temperature can thus approach zero at fixed charge while the entropy remains of order the central charge. What accounts for this macroscopic entropy in the absence of a supersymmetric ground-state degeneracy? One possible resolution involves quantum fluctuations of the near-horizon geometry \cite{Turiaci}. At fixed charge the energy above extremality is quadratic in temperature. Sufficiently close to extremality, this energy becomes comparable to the energy of a single thermal excitation, and the classical equation of state ceases to be reliable~\cite{PreskillEtAl}.

As the mass of a Reissner--Nordstr\"om black hole is lowered at fixed charge, does a classical instability set in before quantum corrections to its thermodynamics become important?
A prediction for the quantum corrections to a given black hole requires an embedding in a well-defined theory of quantum gravity.
In a string compactification, an RN solution of the Einstein--Maxwell equations comes with additional matter whose dynamics and couplings are fixed by the choice of compactification.
Furthermore, an RN black hole in $\mathrm{AdS}_d$ uplifts to a ten-dimensional black hole whose horizon is uniformly smeared over the compactification manifold $\mathcal M_{10-d}$.
As the mass is reduced, a classical instability can set in while classical supergravity is still reliable. Such an instability can either preserve the homogeneity of the horizon over $\mathcal M_{10-d}$ (Type-A) or lead to localization of the horizon on $\mathcal M_{10-d}$ (Type-B).
The instability may lead to a new equilibrium phase of black holes. If the entropy of this phase vanishes in the extremal limit, the tension with the third law of thermodynamics is resolved already within classical supergravity.
In the holographic dual, this would correspond to a low-temperature phase transition of the boundary conformal field theory.
At fixed ratio of the conserved charge to the central charge, the temperature at which the classical instability sets in remains finite in units of the inverse boundary sphere radius as the central charge is taken to infinity.
By contrast, the temperature at which near-extremal quantum corrections become important is suppressed by the inverse central charge~\cite{Turiaci}.

Type-A instabilities of RN black holes in $\mathrm{AdS}_d$ can be analyzed within a consistent truncation of ten-dimensional supergravity on $\mathcal M_{10-d}$.
We consider two distinct perturbative channels within this truncation.
A scalar charged under the black hole $U(1)_R$ can condense, spontaneously breaking the $R$-symmetry of the boundary theory~\cite{GubserOnset,HHH}.
Alternatively, a conserved charge density can clump, breaking the spatial homogeneity of the thermal state~\cite{GIKS,BuchelStriped}.\footnote{The instabilities studied in this paper are perturbative. A distinct decay channel is the nucleation of D3--anti-D3 pairs, an example of the ``Fermi seasickness'' mechanism~\cite{HPST} discussed for baryonic black branes on the conifold in~\cite{HKPT,baryon}. The nucleation rate is nonperturbative in the string coupling $g_s$ and is exponentially suppressed in the large-$N$ limit at fixed 't~Hooft coupling considered here.}
The superconducting instability is known for black branes in type IIB compactifications~\cite{GHPT,flux}. By continuity, an isolated planar threshold should persist when the boundary theory is placed on a sufficiently large sphere. Indeed, a branch of spherical black holes with charged scalar hair bifurcates from the RN family in a truncation on $S^5$~\cite{BMP}.
In the clumping channel, the RN black hole is neutral under an additional $U(1)$ of the consistent truncation.
The corresponding charge density can become spatially inhomogeneous while the total charge under this $U(1)$ remains zero. The onset depends on the matter content of the compactification and on which charge the black hole carries~\cite{baryon,BM,mem}. On a spatial sphere the spectrum of charge fluctuations is discrete, and curvature can stabilize a mode that grows in flat space~\cite{STU}.

The localization instability (Type-B) is ten-dimensional.
A horizon initially uniform over the compactification manifold $\mathcal M_{10-d}$ can develop a larger area density in some regions than in others while preserving the spatial symmetries of the boundary state.
In the dual conformal field theory, localization corresponds to spontaneous breaking of global symmetries associated with the isometries of $\mathcal M_{10-d}$.
The Type-A instabilities considered in this paper preserve a subgroup of these isometries acting transitively on the compactification manifold, and thus preserve its homogeneity.

The localization threshold for a Schwarzschild--AdS black hole uniformly smeared over $S^5$ was first identified in~\cite{HR}.
The growth rates were computed in~\cite{BL}, and branches of nonuniform black holes were constructed in~\cite{DSW}.
For an uncharged black hole, the linearized localization equation extends to any compact Einstein five-manifold and depends on its geometry only through an eigenvalue of the scalar Laplacian~\cite{univ}.
For an $R$-charged black hole, the uplift rotates on the internal space, and the metric perturbation couples to the five-form flux.
An entropy comparison with rotating black holes suggested that spinning branes can localize~\cite{CPS}.
As we demonstrate in this paper, there are two qualitatively distinct classes of localization instabilities.
Some are continuously connected to localization instabilities of uncharged black holes and disappear for sufficiently large black holes.
Others are induced by the $R$-charge and are continuously connected to instabilities of black branes upon decompactification of the boundary sphere.

In this paper we present a case study of the perturbative stability of spherical RN black holes on the conifold in the supergravity approximation.
These black holes are dual to thermal states of the $SU(N)\times SU(N)$ Klebanov--Witten (KW) gauge theory~\cite{KW} on a round three-sphere at finite $R$-charge density, in the large-$N$ limit and at large 't~Hooft coupling.
The dual geometries are asymptotic to $\mathrm{AdS}_5\times\T$.
For the same theory on flat space, the fluxified black brane has a lower grand potential density than the RN black brane below the superconducting onset, while at fixed energy and $R$-charge densities the scalarized black brane has higher entropy density near the onset~\cite{flux}.
Whether the thermodynamically dominant phase has vanishing entropy in the zero-temperature limit remains an open question.
Addressing it requires following the ordered phases to low temperatures.
Here we adopt a microcanonical perspective and ask which of the instabilities studied in this paper a spherical RN black hole encounters first as its mass is reduced at fixed $R$-charge.\footnote{Reference~\cite{baryon} studied $R$-charge clumping on a baryonically charged black brane. Here we extend that analysis to baryonic charge clumping on an $R$-charged black hole.}
Since the temperature need not decrease monotonically along this trajectory, the ordering of the instabilities cannot in general be inferred from their critical temperatures.

The rest of the paper is organized as follows. In section~\ref{sec:five} we discuss the common RN background and its superconducting and baryonic charge clumping instabilities. In section~\ref{sec:loc} we study localization of the horizon on $\T$. We compare the onsets and conclude in section~\ref{sec:conc}. We leave the details of the five- and ten-dimensional fluctuation equations to appendices~\ref{app:five} and~\ref{app:ten}, respectively. Appendix~\ref{app:thermodynamics} discusses local thermodynamic stability. In appendix~\ref{app:numchecks} we summarize the consistency checks on our numerical results. In appendix~\ref{app:scalar-order} we prove that the onset of $\Delta=3/2$ scalar localization precedes both singlet superconductivity and baryonic charge clumping, and that both scalar localization instabilities persist as the black hole approaches extremality.

\section{Type-A: instabilities of RN black holes in the supersymmetric consistent truncation on the \texorpdfstring{$\T$}{T(1,1)} coset}\label{sec:five}

The two $SU(2)$ flavor symmetries of the KW model act on the two doublets of bifundamental chiral fields, $A_i$ and $B_j$, respectively. In the gravity dual they act as isometries of the coset $\T=(SU(2)\times SU(2))/U(1)$. The Cassani--Faedo (CF) model~\cite{CF} is the most general consistent truncation of type IIB supergravity on $\T$ that preserves this $SU(2)\times SU(2)$ symmetry. It retains all the singlets, including massive Kaluza--Klein modes. The resulting five-dimensional theory is $\mathcal N=4$ gauged supergravity coupled to three vector multiplets. The KW vacuum preserves $\mathcal N=2$ supersymmetry in five dimensions.

The superconducting and baryonic clumping instabilities can each be studied in a separate consistent subtruncation of the CF model. In the superconducting channel an operator carrying $R$-charge can condense, breaking $U(1)_R$ while preserving spatial homogeneity on the boundary sphere. In the clumping channel the baryon density can become spatially nonuniform at zero total baryon number, while $U(1)_R$ remains unbroken. The homogeneous $R$-charged RN black hole is a solution of both truncations.

The ten-dimensional metric supplies the five-dimensional metric $g_{\mu\nu}$, the gauge field $A$ associated with rotations of the circle fibre of $\T$ (the Reeb isometry), and the metric scalars. Of these, $u$ and $v$ set the sizes of the four-dimensional base and the fibre, $w_{\rm geom}$ sets the relative sizes of the two base spheres, and $\tau e^{i\theta}$ describes the complex deformation of the conifold. The type IIB dilaton and axion are $\phi$ and $C_0$. In the expansion of the NSNS and RR two-form potentials, the coefficients of the $SU(2)\times SU(2)$-invariant two-forms $\Phi$ (real) and $\Omega$ (complex) are $(b^\Phi,b^\Omega)$ and $(c^\Phi,c^\Omega)$, respectively. The RR four-form gives the scalar $a$ and the vectors $a_1^J$ and $a_1^\Phi$, where $J$ is the invariant K\"ahler form. The vector $a_1^\Phi$ comes from the harmonic three-form on $\T$.

We first give the effective action on the CF branch with the Betti hypermultiplet, following~\cite{flux,Buchel14051518}. On this branch $w_{\rm geom}=a_1^\Phi=0$. Here $X_5$ denotes the five-dimensional spacetime, $\star$ is the Hodge dual of $g_{\mu\nu}$, and $\kappa_5$ is the five-dimensional gravitational coupling. We use the form inner product $X\cdot Y=X_{\mu_1\ldots\mu_r}Y^{\mu_1\ldots\mu_r}/r!$, with $X^2=X\cdot X$ and $|Z|^2=Z\cdot Z^*$. In these conventions the scalar and vector kinetic terms $K_{\rm scal},K_{\rm vect}$ and the potential $V$ enter the action as
\begin{equation}\label{eq:cf-action}
 2\kappa_5^2 S=\int_{X_5}(R-K_{\rm scal}-K_{\rm vect}-V)\star1
   +\int_{X_5} A\wedge\dd a_1^J\wedge\dd a_1^J .
\end{equation}
The two three-form field strengths enter through the same quadratic form. For a real $x$ and a complex $z$ of the same form degree, we define
\begin{align}
 {\cal K}(x,z)={}&\cosh(2\tau)x^2+\cosh^2\!\tau\,|z|^2
       -\sinh^2\!\tau\,\re(e^{-2i\theta}z^2) \nonumber\\
 &+2\sinh(2\tau)\,x\cdot\re(i e^{-i\theta}z).
\end{align}
We denote the NSNS and RR three-form flux parameters in the normalization of~\cite{flux} by $p_3,q_3$, and the five-form flux by $k$. The KW choice is $p_3=q_3=0$, $k=2$ in AdS units. We write $D b^\Phi=\dd b^\Phi-p_3 A$, $D c^\Phi=\dd c^\Phi-q_3 A$, and $D=\dd-3iA$ on $b^\Omega,c^\Omega$. The relevant components of the three- and five-form field strengths are
\begin{align}
 h_1^\Phi&=D b^\Phi, & g_1^\Phi&=D c^\Phi-C_0 h_1^\Phi,\nonumber\\
 h_1^\Omega&=D b^\Omega, & g_1^\Omega&=D c^\Omega-C_0 h_1^\Omega,\nonumber\\
 h_0^\Omega&=3i b^\Omega, & g_0^\Omega&=3i(c^\Omega-C_0 b^\Omega),\label{eq:cf-fluxes}
\end{align}
\begin{align}
 f_0={}&k+p_3 c^\Phi-q_3 b^\Phi+3\im(b^\Omega(c^\Omega)^*),\nonumber\\
 f_1={}&\dd a-2a_1^J-kA+\tfrac12(q_3 b^\Phi-p_3 c^\Phi)A \nonumber\\
 &+\tfrac12\big[c^\Phi D b^\Phi-b^\Phi D c^\Phi
       +\re(b^\Omega(D c^\Omega)^*-c^\Omega(D b^\Omega)^*)\big].
\end{align}
With these definitions the kinetic terms are
\begin{align}
 K_{\rm scal}={}&\tfrac{28}{3}(\dd u)^2+\tfrac43(\dd v)^2
   +\tfrac83\dd u\cdot\dd v+(\dd\tau)^2
   +\sinh^2\!\tau\,(\dd\theta-3A)^2 \nonumber\\
 &+\tfrac12(\dd\phi)^2+\tfrac12e^{2\phi}(\dd C_0)^2+2e^{-8u}f_1^2 \nonumber\\
 &+e^{-4u}\big[e^{-\phi}{\cal K}(h_1^\Phi,h_1^\Omega)
                +e^\phi{\cal K}(g_1^\Phi,g_1^\Omega)\big],\nonumber\\
 K_{\rm vect}={}&\tfrac12 e^{8(u+v)/3}(\dd A)^2
                +e^{-4(u+v)/3}(\dd a_1^J)^2 .
\end{align}
The potential receives contributions from the internal curvature $R_{\T}$, the five-form, and the three-forms,
\begin{align}
 V={}&-e^{-(8u+2v)/3}R_{\T}+2e^{-(32u+8v)/3}f_0^2 \nonumber\\
 &+e^{-(20u+8v)/3}\big[e^{-\phi}{\cal K}(p_3,h_0^\Omega)
              +e^\phi{\cal K}(q_3-p_3 C_0,g_0^\Omega)\big],\nonumber\\
 R_{\T}={}&-4e^{-4u+2v}+24e^{-2u}\cosh\tau-9e^{-2v}\sinh^2\!\tau .
 \label{eq:cf-potential}
\end{align}

At the KW vacuum the vector mass eigenstates are $\cA=A-2a_1^J$, $\mathcal V=A+a_1^J$, and $a_1^\Phi$. The two massless vectors $\cA$ and $a_1^\Phi$ are dual to the conserved $U(1)_R$ and $U(1)_B$ currents, respectively. The baryonic charges of $A_i$ and $B_j$ are $+1$ and $-1$. The vector $\mathcal V$ acquires its mass through the combination $\dd a-2\mathcal V$ in $f_1$ and is dual to a dimension-seven vector operator. Table~\ref{tab:cf} gives the bosonic singlet spectrum at the KW vacuum~\cite{CF}. We denote by $W_1,W_2$ the field-strength superfields of the two $SU(N)$ gauge factors, and by $\Delta$ the operator dimension. The two chiral primaries $\cO_F$ and $\cO_S$ both carry $R$-charge two. The five-dimensional $p$-forms $b_p$ and $c_p$ descend from the NSNS and RR two-form potentials, respectively, while the complex two-form $a_2^\Omega$ descends from the RR four-form.

\begin{table}[tb]
\centering\small
\setlength{\tabcolsep}{4pt}
\begin{tabular}{@{}cp{.27\linewidth}cp{.48\linewidth}@{}}
\toprule
Section & Bulk field & $\Delta$ & KW operator or source\\
\midrule
--- & $g_{\mu\nu}$, $\cA$ & $4,3$ & Stress tensor and $R$-current\\
\ref{sec:sc} & $b^\Omega-i c^\Omega$ & $3$ & $\cO_F=\tr(W_1^2+W_2^2)$\\
--- & $\phi,C_0$ & $4$ & Marginal operators sourced by the sum of the complexified gauge couplings\\
\ref{sec:sc} & $\tau e^{i\theta}$ & $3$ & $\cO_S=\tr(W_1^2-W_2^2)$\\
--- & $b^\Phi,c^\Phi$ & $4$ & Marginal operators sourced by the difference of the complexified gauge couplings\\
\ref{sec:baryon} & $w_{\rm geom}$ & $2$ & Scalar in the baryonic current multiplet, proportional to $\tr(\sum_i A_i A_i^\dagger-\sum_j B_j^\dagger B_j)$ up to gauge completion\\
\ref{sec:baryon} & $a_1^\Phi$ & $3$ & Baryonic current\\
--- & $u-v,\ \mathcal V,\ b^\Omega+i c^\Omega,\ 4u+v$ & $6,7,7,8$ & Components of the long multiplet with lowest component $\sum_{i=1}^2\tr(W_i^2\bar W_i^2)+\cdots$\\
--- & $b_1,c_1,\ a_2^\Omega,\ b_2,c_2$ & $5,5,5,6,6$ & Components of the massive gravitino multiplet dual to $\sum_{i=1}^2\tr(W_i^2\bar W_{i\dot\alpha})+\cdots$\\
\bottomrule
\end{tabular}
\caption{CF mass eigenstates at $\phi=C_0=0$ and their KW duals~\cite{CF}. The first column indicates where we analyze the corresponding instability.}\label{tab:cf}
\end{table}

Both truncations remove the massive gravitino multiplet of the CF model~\cite{CF}. In the bosonic sector this sets $b_1=c_1=b_2=c_2=b^J=c^J=a_2^\Omega=0$. Here the subscripts give the form degree on $X_5$, and $b^J,c^J$ multiply the invariant K\"ahler form $J$. The two truncations differ in which Betti multiplet they retain.
\begin{itemize}
\item \emph{Superconductivity.} We keep the Betti hypermultiplet $(\tau e^{i\theta},b^\Phi,c^\Phi)$ and set the Betti vector multiplet $(a_1^\Phi,w_{\rm geom})$ to zero. This gives~\eqref{eq:cf-action}. With $p_3=q_3=0$, $k=2$, the axion-free choice $C_0=0$ and the gauges $a=\theta=0$ used in~\cite{flux}, the fields are
\[
 g_{\mu\nu},\quad \cA,\mathcal V,\quad u,v,\phi,\tau,\quad
 b^\Phi,c^\Phi,\quad b^\Omega,c^\Omega .
\]
This is the action in eq.~(2.39) of~\cite{flux}. For fluctuations about the undeformed RN solution it is convenient to keep the complex field $\tau e^{i\theta}$. Its condensation gives scalarization, while condensation of $b^\Omega-i c^\Omega$ gives fluxification.

\item \emph{Baryonic charge clumping.} We keep $(a_1^\Phi,w_{\rm geom})$ and set the Betti hypermultiplet to zero, $\tau e^{i\theta}=b^\Phi=c^\Phi=0$, with $p_3=q_3=0$. We further set $b^\Omega=c^\Omega=0$ and take the axion and dilaton constant, $C_0=\phi=0$. At $k=2$ the remaining fields are
\[
 g_{\mu\nu},\quad \cA,\mathcal V,a_1^\Phi,\quad u,v,w_{\rm geom},a .
\]
This is the consistent truncation of eq.~(2.24) of~\cite{baryon}. The scalar $a$ can be removed by a gauge choice. In this truncation the two RR vector kinetic terms are
\[
 \tfrac12 e^{-4(u+v)/3}
 \left[e^{-4w_{\rm geom}}\big(\dd a_1^J+\dd a_1^\Phi\big)^2
       +e^{4w_{\rm geom}}\big(\dd a_1^J-\dd a_1^\Phi\big)^2\right]
\]
in $K_{\rm vect}$~\cite{CF,HKPT}. An electric background for $a_1^J$ therefore couples the fluctuations of $w_{\rm geom}$ and $a_1^\Phi$ already at linear order (section~\ref{sec:baryon}).
\end{itemize}

The metric, the graviphoton, the scalars $u,v$ and the massive vector $\mathcal V$ occur in both truncations. To obtain their common RN sector we set all matter fields to their KW vacuum values, in particular $u=v=0$ and $\mathcal V=0$. Thus $A=\cA/3$, $a_1^J=-\cA/3$, and only the metric and the graviphoton remain. With $F_R=\dd\cA$, the action in AdS units is
\begin{equation}\label{eq:cf-minimal}
 2\kappa_5^2 S_{\rm min}
 =\int_{X_5}\big(R+12-\tfrac1{12} F_{R\,\mu\nu}F_R^{\mu\nu}\big)\star1
 +\tfrac1{27}\int_{X_5}\cA\wedge F_R\wedge F_R .
\end{equation}
This is minimal five-dimensional $\mathcal N=2$ gauged supergravity. It contains the entire RN family.

The AdS radius is $L$, and the radius of the boundary $S^3$ is $L_3$. We choose the radial coordinate $\rho$ so that a bulk three-sphere at fixed $\rho$ has radius $L\rho$, and use the dimensionless time $t=t_{\rm phys}/L_3$. We denote the unit round metric by $\dd\Omega_3^2$. Our spherical ansatz and its RN solution are
\begin{align}
 L^{-2}\dd s_5^2 &=-F(\rho)\dd t^2+\frac{\dd\rho^2}{F(\rho)}+\rho^2\dd\Omega_3^2,
 & \cA &=\cA_t(\rho)\dd t, \nonumber\\
 F(\rho)&=1+\rho^2-\frac{M}{\rho^2}+\frac{Q^2}{\rho^4},
 &\cA_t(\rho)&=\nu\left(1-\frac{h^2}{\rho^2}\right).
 \label{eq:rn}
\end{align}
Here $M$ and $Q$ are the dimensionless mass and electric charge parameters of the RN black hole. The parameter $h$ is the outer horizon radius in AdS units, and $\nu=\mu L_3$ is the boundary value of the time component of the bulk gauge potential $\cA$ in the gauge $\cA_t(h)=0$. We follow the chemical potential convention of \cite{flux}. An operator of conventional $R$-charge two couples with unit charge to $\cA$. The chemical potential conjugate to conventional $R$-charge is $\mu/2$. The two independent parameters can be taken to be $h$ and $Q$, with
\begin{equation}
 M=h^2+h^4+\frac{Q^2}{h^2},\qquad
 \nu=\frac{3Q}{h^2},\qquad
 T L_3=\frac{F'(h)}{4\pi}=\frac{1+2h^2-Q^2/h^4}{2\pi h}.
 \label{eq:thermo}
\end{equation}
Throughout, a prime on a function of $\rho$ denotes its radial derivative.

To recover the charged black brane, we decompactify the boundary sphere, $L_3\to\infty$, at fixed nonzero $T$ and $\mu$. It follows from~\eqref{eq:thermo} that $h\to\infty$ and
\[
 \frac{|Q|}{h^3}\longrightarrow \xi,\qquad
 \frac{T}{|\mu|}=\frac{2-\xi^2}{6\pi\xi},\qquad 0<\xi<\sqrt{2}.
\]
In this limit the total $R$-charge grows with the boundary volume. We distinguish this limit from the approach to extremality at fixed $Q$ and $L_3$.

At leading order in the large-$N$ expansion, the central charges of the $SU(N)\times SU(N)$ KW theory are
\[
 a=c=\frac{\pi L^3}{8G_5}=\frac{27}{64}N^2\,,
\]
where $G_5$ is the five-dimensional Newton constant, with $\kappa_5^2=8\pi G_5$. The energy above the KW vacuum on $S^3$, $E-E_{\rm vac}$,\footnote{At fixed $L_3$ we subtract the same Casimir energy $E_{\rm vac}$ for all black hole charges. The reference state is the uncharged KW vacuum, dual to global $\mathrm{AdS}_5$ ($M=Q=0$). In the minimal holographic renormalization scheme, $E_{\rm vac}=3c/(4L_3)$~\cite{BK}. A finite boundary $R^2$ counterterm shifts $E$ and $E_{\rm vac}$ by the same amount, leaving $E-E_{\rm vac}$ invariant.} the Bekenstein--Hawking entropy $S$, and the conserved $R$-charge $\mathcal Q_R$ are given by
\begin{equation}
 (E-E_{\rm vac})L_3=3cM,\qquad S=4\pi c h^3,\qquad
 \mathcal Q_R=4c Q.
 \label{eq:extensive}
\end{equation}
They obey $\dd E=T\,\dd S+(\mu/2)\dd\mathcal Q_R$ at fixed $L_3$. The sign of $Q$ depends on the orientation of the internal fibre. We use $q=-Q$ in the ten-dimensional boundary-nonrotating frame of section~\ref{sec:loc}. All onset comparisons use $|q|=|Q|$.

At fixed nonzero $Q$, the RN black hole reaches extremality at the unique radius $h_e>0$ satisfying $Q^2=h_e^4(1+2h_e^2)$. Its extremal mass parameter and entropy are $M_e=2h_e^2+3h_e^4$ and $S_e=4\pi c h_e^3$. Expanding the entropy about $T=0$ at fixed $Q$, we find
\begin{equation}
 S=S_e+\frac{4\pi^2 T}{T_{\rm break}}+O(T^2),
 \qquad T_{\rm break} L_3=\frac{8\pi(1+3h_e^2)}{3h_e S_e}.
 \label{eq:tbreak}
\end{equation}
To see the physical meaning of $T_{\rm break}$, let $E_e$ be the energy of the extremal black hole at the same charge. The first law then gives
\[
 E-E_e=\frac{2\pi^2 T^2}{T_{\rm break}}+O(T^3).
\]
The energy above extremality thus decreases quadratically with $T$, while the energy of a typical thermal quantum is of order $T$. The two become comparable at $T\sim T_{\rm break}$, where quantum fluctuations of the near-horizon geometry become important and the classical RN equation of state ceases to be reliable~\cite{PreskillEtAl,Turiaci}.

At fixed $Q$, $h_e$ is independent of $N$ and $S_e\propto N^2$. It follows that $T_{\rm break}L_3=O(N^{-2})$. By contrast, the classical instabilities studied below set in at $TL_3=O(N^0)$. To determine which instability is encountered first as the mass is reduced at fixed charge, we find it convenient to use
\begin{equation}
 \left.\frac{\partial M}{\partial h}\right|_Q=4\pi(T L_3)h^2>0
 \label{eq:order}
\end{equation}
at every nonextremal outer horizon. The first instability is therefore the one with the largest onset radius, even when the temperature has a turning point along the fixed-charge family.

\subsection{\texorpdfstring{$SU(2)\times SU(2)$}{SU(2) x SU(2)}-invariant superconducting instabilities}\label{sec:sc}

We extend the planar fluxification and scalarization calculation of \cite{flux} to a spherical horizon. A condensate of $\cO_F$ turns on three-form flux. A condensate of $\cO_S$ deforms the conifold metric. In both cases the order is homogeneous on the boundary sphere. The equality of their planar thresholds follows directly from the quadratic action and survives finite curvature (see appendix~\ref{app:chiral-checks}). For either $Z=b^\Omega-i c^\Omega$ or $Z=\tau e^{i\theta}$, the quadratic Lagrangian on the RN background is proportional to $-|(\nabla-i\cA)Z|^2+3|Z|^2$ in AdS units. Both fields thus have $m^2L^2=-3$, corresponding to $\Delta=3$ in the KW theory. As shown in table~\ref{tab:cf}, the flux mode is dual to $\cO_F=\tr(W_1^2+W_2^2)$ and the conifold deformation is dual to $\cO_S=\tr(W_1^2-W_2^2)$. The RN stress tensor and electric current are unchanged to first order in $Z$. At this order, the flux and scalar modes also decouple from each other.

Both $\cO_F$ and $\cO_S$ are $SU(2)\times SU(2)$ singlets. The KW theory also contains the chiral primary $\tr(A_iB_j)$ of dimension $\Delta=3/2$ and $R$-charge one~\cite{KW,KWalt}. It transforms in the $(\mathbf 2,\mathbf 2)$ of $SU(2)\times SU(2)$, so its dual scalar lies outside the CF truncation. A spatially homogeneous condensate of this operator would break both $U(1)_R$ and part of the flavor symmetry. The corresponding fluctuation deforms the horizon over $\T$. We study this Type-B instability in section~\ref{sec:delta15}. A second nonsinglet, of dimension three and $R$-charge two, has exactly the same linear spectrum as the two singlets considered here (section~\ref{sec:delta3}).

For either singlet, we write the perturbation as $e^{-iwt}Z(\rho)$, where $w=\omega_{\rm phys} L_3$. A mode grows for $\im w>0$. Both fluctuations satisfy
\begin{equation}
 \frac{1}{\rho^3}(\rho^3 F Z')'
 +\left[\frac{(w+\cA_t)^2}{F}+3\right] Z=0.
 \label{eq:chiral}
\end{equation}
Here $F(\rho)$ is the metric function and $\cA_t(\rho)$ is the time component of the bulk gauge potential of the RN black hole, both given in~\eqref{eq:rn}. At the horizon we impose the ingoing boundary condition~\cite{KovtunStarinets}, $Z\propto(\rho-h)^{-iw/(4\pi T L_3)}$. Near the AdS boundary, $\rho\to\infty$, the solution has the expansion
\[
 Z(\rho)=\frac{J}{\rho}+\frac{1}{\rho^3}
 \left[V+\frac{J}{2}\big((w+\nu)^2-1\big)\ln\rho\right]
 +O\!\left(\frac{\ln\rho}{\rho^5}\right),
\]
where $\nu=\cA_t(\infty)$. The coefficient $J$ is the source for $\cO_F$ or $\cO_S$, depending on the fluctuation. The logarithmic coefficient is fixed by $J$. The independent coefficient $V$ determines the expectation value of the same operator, up to an overall normalization and local terms proportional to the source.

\begin{figure}[!htbp]
\centering\includegraphics[width=\linewidth]{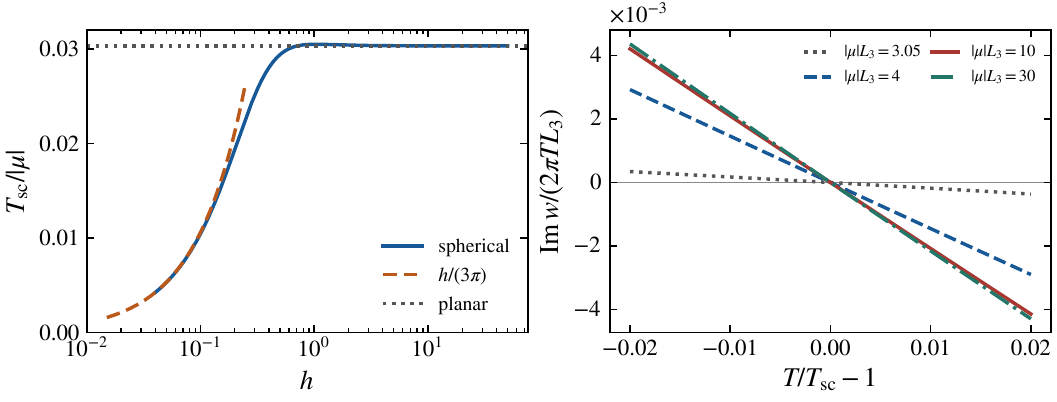}
\caption{Common onset of fluxification and scalarization. The left panel shows $T_{\rm sc}/|\mu|$ as a function of the horizon radius $h$. The orange dashed line is the small-$h$ asymptote $h/(3\pi)$, and the dotted line is the planar limit~\cite{flux}. The right panel shows the growth rate at fixed chemical potential. The modes grow below $T_{\rm sc}$. Both panels also apply to the $\Delta=3$ scalar localization mode of section~\ref{sec:delta3}.}\label{fig:chiral}
\end{figure}

As shown in appendix~\ref{app:chiral-checks}, a marginal mode necessarily has $w=0$ in our gauge. To locate the onset of the superconducting instability, we follow the static response $V/J$ as we vary the RN background, as in~\cite{BuchelCascadingdS}. At a pole, the horizon-regular solution has $J=0$ and $V\ne0$. It therefore falls off as $V/\rho^3$ and is normalizable. The nodeless solution determines the common onset of fluxification and scalarization, which we denote by $T_{\rm sc}$. We then follow its quasinormal frequency across the onset to determine on which side $\im w>0$.

Figure~\ref{fig:chiral} gives the common critical temperature $T_{\rm sc}$. For small $h$ the onset approaches $|\nu|=3$ from above. In empty global AdS the lowest normalizable mode of a dimension-three operator has energy $3/L_3$, and at $\nu=3$ its radial wave function $Z_0=(1+\rho^2)^{-3/2}$ solves \eqref{eq:chiral} at zero frequency. The order-$h^2$ perturbations of the metric and the electric potential cancel in the shift of this eigenvalue. Thus $|\nu|-3=o(h^2)$, and the RN temperature in \eqref{eq:thermo} gives
\[
 \frac{T_{\rm sc}}{|\mu|}=\frac{1+2h^2-\nu^2/9}{2\pi h|\nu|}
 \ \sim\ \frac{h}{3\pi}\,,\qquad h\to0 .
\]
This is the small-radius asymptote in the left panel. For large $h$ we recover the planar value $T_{\rm sc}/|\mu|\simeq0.030338$~\cite{flux}. At fixed $\nu=3.05$, for example, the static susceptibility diverges at $T_{\rm sc}L_3\simeq0.076174$, and the pole moves into the upper half-plane on cooling.

The two condensates have the same linear onset, but the resulting equilibrium phases have different thermodynamics in the black-brane case~\cite{flux}. For black branes at fixed chemical potential, the fluxified phase has lower grand potential density than RN just below $T_{\rm sc}$, while the scalarized branch extends to $T>T_{\rm sc}$. At fixed energy and $R$-charge densities, the scalarized phase has the highest entropy density of the branches compared near the onset~\cite{flux}. The corresponding comparison on $S^3$ requires the nonlinear fluxified and scalarized black hole solutions. We leave their construction and thermodynamic analysis to future work.

\subsection{Baryonic charge clumping}\label{sec:baryon}

The RN background has vanishing baryonic chemical potential, $\mu_B=0$, and vanishing total baryonic charge, $\mathcal Q_B=0$. The baryonic charge density can nevertheless have opposite signs in different regions of the boundary $S^3$. We use the bulk normalization $B=a_1^\Phi$ for the baryonic chemical potential $\mu_B$ and charge $\mathcal Q_B$ (see appendix~\ref{app:thermohessian} for the conversion to conventional baryon number).

We use the general Einstein--Maxwell--scalar master field formalism of~\cite{STU}.\footnote{The master equations for neutral and charged black holes~\cite{KIneutral,KIcharged} were extended in~\cite{JRR} to Einstein--Maxwell theory coupled to a single scalar. In five dimensions, \cite{BuchelExtendedHorizons} developed the formalism for Einstein gravity coupled to multiple scalars with an arbitrary potential. The most general formulation for this class of black holes with maximally symmetric horizons is given in appendix A of~\cite{STU}, which also allows multiple Abelian gauge fields with scalar-dependent gauge couplings.} The calculation is a straightforward extension of the analysis in appendix B.4 of~\cite{STU} for longitudinal off-diagonal charge fluctuations of the equal-charge STU black hole~\cite{BehrndtCveticSabra}.

Let $Y_n(\Omega)$ be a scalar harmonic on the unit $S^3$, with $-\nabla^2_{S^3}Y_n=k^2Y_n$ and $k^2=n(n+2)$. The homogeneous density harmonic, i.e., $n=0$, changes the total baryon number and is therefore excluded. For $n\geq1$, the Betti vector $B$ and the scalar $W=\delta w_{\rm geom}$ are odd under interchange of the two internal spheres. All RN background fields are even, so the linearized equations close on $B$ and $W$.

\begin{figure}[!htbp]
\centering\includegraphics[width=\linewidth]{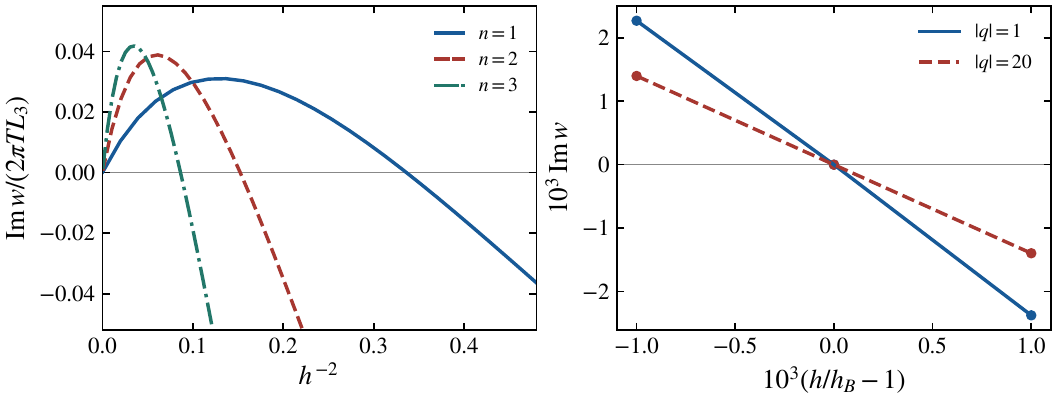}
\caption{Growth of baryonic charge fluctuations on the boundary sphere. The left panel shows a family with $Q^2/h^4=(3/2)(h^2+2/5)$, corresponding to the common dimensionless STU charge parameter $\kappa_1=\kappa_2=\kappa_3=\kappa=3/2$ in~\cite{STU} (see appendix~\ref{app:thermostu}). As the curvature in horizon units increases, the higher harmonics cross back into damping first. The right panel shows the boundary dipole near its critical radius $h_B$ for two fixed charges. The dots are computed frequencies.}\label{fig:baryonic}
\end{figure}

Harmonics with different $n$ decouple at linear order. For a single harmonic, we write
\[
\begin{aligned}
 W &= e^{-iwt}\,U_0(\rho)\,Y_n(\Omega),\\
 B &= e^{-iwt}\Big[Y_n(\Omega)\big(B_t(\rho)\,\dd t+B_\rho(\rho)\,\dd\rho\big)
                  +B_L(\rho)\,\dd_{S^3}Y_n(\Omega)\Big].
\end{aligned}
\]
Here $\dd_{S^3}Y_n$ is the angular gradient of the same harmonic. The radial electric field is $(\dd B)_{\rho t}=e^{-iwt}Y_n(B_t'+iwB_\rho)$, where a prime denotes $\dd/\dd\rho$. Its coupling to $W$ in the RN background gives the gauge-invariant electric displacement. We normalize its radial amplitude as
\[
 U_1(\rho)=\frac{\rho}{2k}\left[B_t'(\rho)+iw B_\rho(\rho)
                  +\frac{4}{3}\cA_t'(\rho)\,U_0(\rho)\right],
 \qquad \cA_t'(\rho)=\frac{6Q}{\rho^3}
\]
(further details can be found in appendix~\ref{app:betti-checks}). With the time dependence factored out, we define
\[
 \mathcal D_n=\frac{1}{\rho^3}\frac{\dd}{\dd\rho}
              \left(\rho^3 F\frac{\dd}{\dd\rho}\right)
              +\frac{w^2}{F}-\frac{k^2}{\rho^2}.
\]
We find in the electric convention of \eqref{eq:rn}
\begin{align}
 0&=(\mathcal D_n+2F'/\rho)U_1+\frac{4kQ}{\rho^4}U_0,\nonumber\\
 0&=(\mathcal D_n+4-8Q^2/\rho^6)U_0+\frac{4kQ}{\rho^4}U_1 .
 \label{eq:betti}
\end{align}
After a constant relative normalization of the fields (see appendices~\ref{app:betti-checks} and~\ref{app:thermostu}), these are precisely the STU equations (B.33)--(B.34) of \cite{STU} on the same RN geometry. This is not a surprise, given that the Betti-vector truncation on $T^{1,1}$ and the STU model have the same vector-multiplet geometry. In both models the RN background carries equal electric fluxes in the two gauge fields whose difference fluctuates. The fluctuation increases one flux and decreases the other by the same amount, so their contributions to the stress tensor cancel at linear order. The scalar partner has mass $m^2L^2=-4$ in both models and enters the two gauge kinetic terms through the factors $e^{+\sqrt{2}\varphi}$ and $e^{-\sqrt{2}\varphi}$, where $\varphi\equiv2\sqrt{2}\,W$ is the canonically normalized Betti scalar. Expanding these terms about the common RN background accounts for both the scalar--electric mixing and the electric contribution to the scalar mass in \eqref{eq:betti}.

As before, we impose ingoing boundary conditions at the future horizon. At the boundary we set the sources for the scalar operator and the baryon current to zero. This requires the logarithmic coefficients of both master fields to vanish. Since the fluctuation equations and boundary conditions agree, baryonic charge fluctuations in the KW theory have the same quasinormal frequencies as off-diagonal charge fluctuations in the STU model, for each harmonic $n\geq1$ on the same RN background.

Given the agreement of the linearized fluctuation equations with those of the STU model, we expect baryonic charge clumping in the decompactification limit of the boundary $S^3$ to have the same hydrodynamic origin as $R$-charge clumping in the planar $\mathcal N=4$ plasma~\cite{GIKS}. Below the critical temperature, the baryon diffusion coefficient becomes negative and long-wavelength fluctuations in the baryon density grow. Spherical harmonics of successively higher degree cease to grow as the curvature is increased, with the dipole surviving longest (see fig.~\ref{fig:baryonic}).

On $S^3$, thermodynamic instability in the baryonic direction is necessary but insufficient for charge clumping. Let $K_B=(\partial\mu_B/\partial\mathcal Q_B)_{S,\mathcal Q_R,L_3}$ be the inverse baryonic susceptibility at $\mathcal Q_B=0$. For every source-free ingoing mode of~\eqref{eq:betti} at $T>0$ and $n\geq1$, we prove in appendix~\ref{app:betti-checks} that
\begin{equation}
 \bigl(\im w>0\ \text{or}\ w=0\bigr)
 \quad\Longrightarrow\quad K_B<0
 \quad\Longleftrightarrow\quad Q^2>h^4(1+h^2) .
 \label{eq:bound}
\end{equation}
The last equivalence follows from the homogeneous response~\eqref{eq:th-kb}. The marginal thermodynamic variation at $K_B=0$ changes the total baryon number. The radial quadratic form for fluctuations that redistribute this charge remains strictly positive there, and even over a finite interval on the $K_B<0$ side.

The same argument applies to both charge-difference modes of the equal-charge STU black hole. This proves the ordering of the thermodynamic and dynamical thresholds observed numerically in the right panel of fig.~2 of~\cite{STU}. We give the precise relation to the Hessian minor $\Delta_2$ of~\cite{STU} in appendix~\ref{app:thermostu}.

\section{Type-B: \texorpdfstring{$\T$}{T(1,1)} localization instabilities}\label{sec:loc}

The horizon of the ten-dimensional RN black hole wraps all of $\T$. In the homogeneous solution the horizon $S^3$ has the same proper radius above every point of $\T$. A localization mode increases this radius over part of $\T$ and decreases it elsewhere, preserving the $SO(4)$ symmetry of the boundary $S^3$. All the modes we study in this section break part of the $SU(2)\times SU(2)$ flavor symmetry of the KW theory. They are absent from the consistent truncations of section~\ref{sec:five}.

We find two classes of localization instabilities. The spin-two modes of sections~\ref{sec:neutral}--\ref{sec:two} are continuously connected to the localization modes of the uncharged black hole~\cite{univ}. Their marginal curves are bounded in horizon radius. Consequently, these branches do not connect to black branes upon decompactification of the boundary sphere, which requires $h\to\infty$ at fixed nonzero $T$ and $\mu$. The scalar instabilities of sections~\ref{sec:delta15} and~\ref{sec:delta3} are induced by the $R$-charge. Both are continuously connected to instabilities of black branes in this limit.

Gubser et al.~\cite{GHPT} studied the onset of condensation of a minimally coupled charged scalar on the RN black brane (eq.~(14) and fig.~2 there). In particular, they pointed out that in the KW theory $\tr(A_iB_j)$ should condense at a higher temperature than the dimension-three singlet. Here we derive the scalar equations directly from the ten-dimensional metric and self-dual five-form perturbations. We show how the corresponding linear modes deform the horizon over $\T$ and determine the onsets and growth rates for spherical black holes. To our knowledge, this is the first direct ten-dimensional derivation of scalar localization instabilities of spherical RN black holes at nonzero $R$-charge.\footnote{The superradiant instability of small RN black holes studied by Bhattacharyya, Minwalla and Papadodimas~\cite{BMP} can also be interpreted as scalar localization on $S^5$. The corresponding $\Delta=2$ scalar belongs to the $\mathbf{20}'$ of $SO(6)$. Upon uplift, its fluctuation induces a variation of the proper radius of the horizon $S^3$ over $S^5$ already at linear order. The retention of such nonsinglets is a special feature of the consistent truncation on $S^5$. In general, a truncation constructed by restricting to singlets under a group of isometries of $\mathcal M_{10-d}$ cannot capture localization modes transforming nontrivially under that group. In particular, both scalar localization modes studied here lie outside the CF truncation.} We are also unaware of any previous calculation of spin-two localization instabilities at nonzero $R$-charge in any type IIB compactification.

The base of the conifold, $\T=(SU(2)\times SU(2))/U(1)$, is a circle bundle over $S^2_1\times S^2_2$. Let $\gamma_i=\dd\theta_i^2+\sin^2\theta_i\,\dd\phi_i^2$ and $v_i=\sin\theta_i\,\dd\theta_i\wedge\dd\phi_i$ denote the metric and volume form of the $i$th unit two-sphere. The unit Einstein metric on $\T$ is
\begin{equation}
 \dd s^2_{\T}=\frac{\gamma_1+\gamma_2}{6}+\frac{\eta^2}{9},\qquad
 \eta=\dd\psi+\cos\theta_1\,\dd\phi_1+\cos\theta_2\,\dd\phi_2,\qquad
 \psi\sim\psi+4\pi .
 \label{eq:t11}
\end{equation}
The $\psi$ circle is the Reeb fibre of $\T$, with connection one-form $\eta$. A scalar harmonic $Y$ carries spins $(j_1,j_2)$ under the two $SU(2)$ factors and integer charge $r_K$ along the Reeb fibre~\cite{Gubser,KK}. In the conventions of~\cite{univ},
\begin{equation}
 \partial_\psi Y=\tfrac{i}{2}r_KY,\qquad -\nabla^2_{\T}Y=\lambda Y,\qquad
 \lambda=6\left[j_1(j_1+1)+j_2(j_2+1)-\frac{r_K^2}{8}\right],
 \label{eq:lambda}
\end{equation}
where
\[
 j_i-\frac{|r_K|}{2}\in\mathbb{Z}_{\geq 0}\,,\qquad i=1,2.
\]
For fixed $(j_1,j_2,r_K)$, the harmonics are labeled by $m_i=-j_i,-j_i+1,\ldots,j_i$ on each sphere. The highest-weight harmonic has $m_i=j_i$ for $i=1,2$. Since the RN background preserves $SU(2)\times SU(2)$, all $(2j_1+1)(2j_2+1)$ choices of $(m_1,m_2)$ obey the same radial equations and have the same quasinormal spectrum. For $(j_1,j_2,r_K)=(0,0,0)$, $Y$ is constant on $\T$. Any change in the radius of the horizon $S^3$ is then the same at every point of $\T$, so the horizon remains uniformly smeared.

\begin{table}[!htbp]
\centering
\renewcommand{\arraystretch}{1.25}
\begin{tabular}{@{}ccccl@{}}
\toprule
Section & $(j_1,j_2,|r_K|)$ & Spin & $\Delta$ & KW operator or superfield \\
\midrule
\ref{sec:neutral} & $(1,0,0)$ & $2$ & $6$ &
 $\tr(Ae^V\bar A e^{-V}J_{\alpha\dot\alpha})_{\mathbf 3}$ \\
\ref{sec:one} & $(\tfrac12,\tfrac12,1)$ & $2$ & $11/2$ &
 $\tr(J_{\alpha\dot\alpha}AB)$ \\
\ref{sec:two} & $(1,1,2)$ & $2$ & $7$ &
 $\tr(J_{\alpha\dot\alpha}(AB)^2)_{\rm sym}$ \\
\midrule
\ref{sec:delta15} & $(\tfrac12,\tfrac12,1)$ & $0$ & $3/2$ &
 $\tr(A_i B_j)$ \\
\ref{sec:delta3} & $(1,1,2)$ & $0$ & $3$ &
 $\tr(A_i B_j A_k B_l)_{\rm sym}$ \\
\bottomrule
\end{tabular}
\caption{KW order parameters for the localization modes~\cite{KW,KWalt,KKops,KK}. Spin and dimension refer to the operator acquiring an expectation value. For spin two we display the superfield containing it. The first row is projected onto the flavor triplet. Interchanging $j_1$ and $j_2$ gives the $(0,1,0)$ dipole. The subscript $\mathrm{sym}$ denotes separate symmetrization of the flavor indices of each $SU(2)$ factor, yielding $j_1=j_2=1$.}\label{tab:loc}
\end{table}

Table~\ref{tab:loc} identifies the order parameters in the boundary theory. For each of the two charged harmonics we study, there are two different order parameters with the same flavor and $R$ quantum numbers. One is a chiral scalar. The other is a symmetric traceless tensor of dimension $\Delta=4+\tfrac32|r_K|$, one unit above the superconformal primary of the graviton multiplet~\cite{KKops,KK}. The charged graviton multiplets are semilong, whereas the neutral dipole belongs to a long multiplet. The superfields are schematic, with $J_{\alpha\dot\alpha}=W_\alpha e^V\bar W_{\dot\alpha}e^{-V}+\cdots$, where $V$ denotes the gauge superfield. Gauge group labels, supersymmetric completion and operator mixing are understood~\cite{KKops}.

It is amusing to see that a spin-two condensate can actually preserve the full $SO(4)$ isometry of the boundary three-sphere. Let $u^\mu$ be the unit time direction on the conformal boundary $\mathbb R\times S^3$, $g^{(0)}_{\mu\nu}u^\mu u^\nu=-1$. Its presence allows a traceless one-point function
\[
 \langle\cO^a_{\mu\nu}\rangle
   =v^a(t)\left(u_\mu u_\nu+\tfrac14 g^{(0)}_{\mu\nu}\right).
\]
The mixed time-space components vanish and the spatial components are proportional to the round metric. The amplitude $v^a$ carries the flavor index $a$ and can break an internal symmetry while preserving every spatial isometry. These spin-two operators are distinct from the conserved stress tensor.

A nonlinear solution can have additional one-point functions. For example, on the scalarized black brane of~\cite{flux}, the condensate of $\cO_S$ sources the massive vector $\mathcal V_t$ at quadratic order, whereas the fluxified branch admits $\mathcal V_t=0$ (see eqs.~(2.61) and (2.66) there).

\begin{figure}[!htbp]
\centering\includegraphics[width=.90\linewidth]{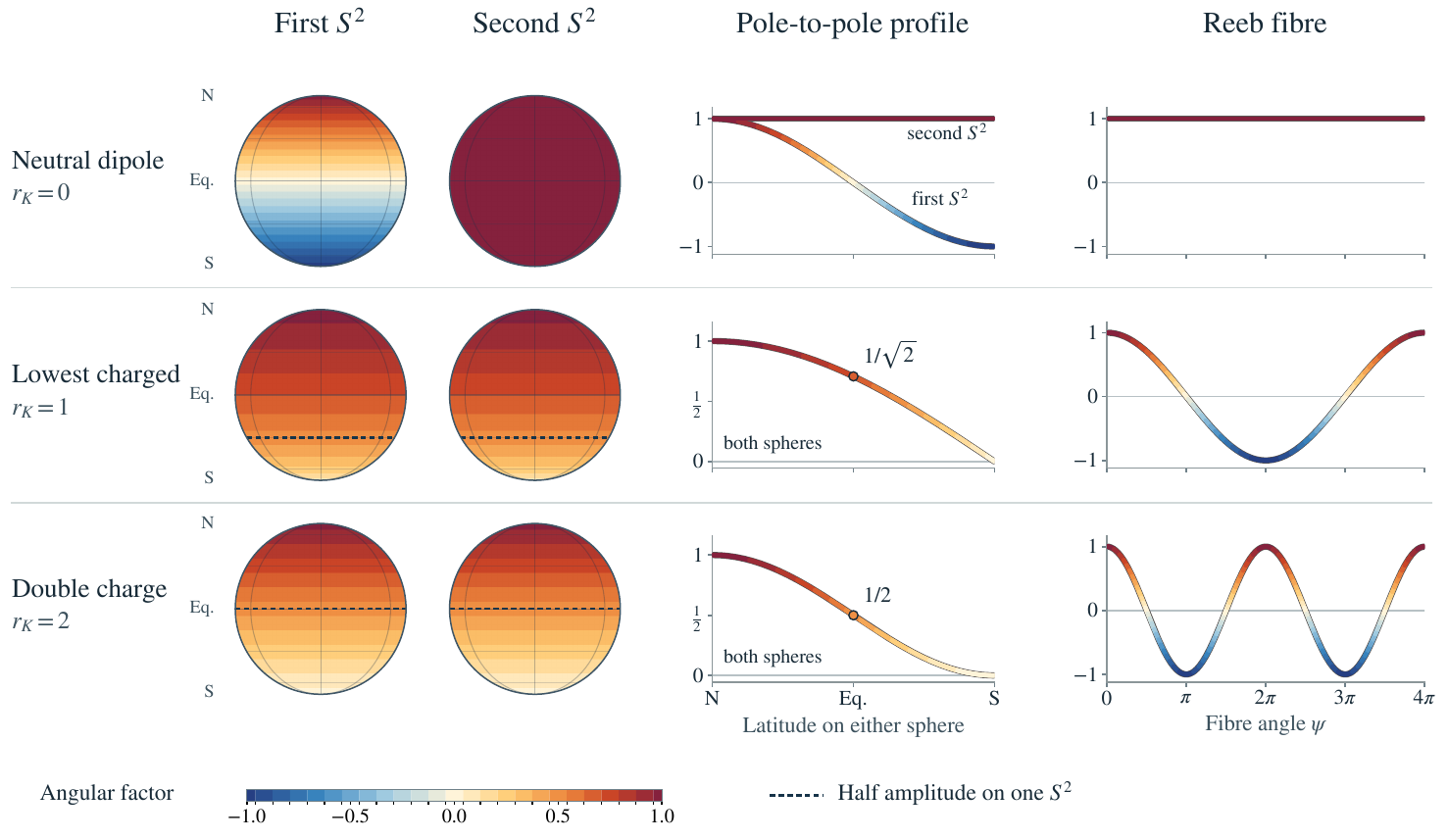}
\caption{Angular profiles of the localization harmonics. The first two columns show the angular factors on the two spheres of the bundle base $S^2_1\times S^2_2$, with north up. The third column plots these factors from pole to pole. For the neutral dipole they are $\cos\theta_1$ and unity. For the charged harmonics shown, the factor on each sphere is $\cos(\theta_i/2)$ for $r_K=1$ and $\cos^2(\theta_i/2)$ for $r_K=2$. The dashed latitude marks half the north-pole amplitude on that sphere. It lies $30^\circ$ south of the equator for $r_K=1$ and at the equator for $r_K=2$. The last column shows the fibre factor $\cos(r_K\psi/2)$ at $t=0$ and $\phi_1=\phi_2=0$. The sphere maps and all curves use the same signed colour scale. Multiplying the two sphere factors by the fibre factor gives the change in the proper radius of the horizon $S^3$, up to the normalization of the mode. The middle row describes both the spin-two mode of section~\ref{sec:one} and the $\Delta=3/2$ scalar of section~\ref{sec:delta15}. The bottom row likewise describes the spin-two mode of section~\ref{sec:two} and the $\Delta=3$ scalar of section~\ref{sec:delta3}.}\label{fig:harmonics}
\end{figure}

The lowest nonconstant harmonic has $(j_1,j_2,|r_K|)=(\tfrac12,\tfrac12,1)$ and $\lambda=33/4$. Its spin-two mode is the first to become unstable as the uncharged black hole shrinks~\cite{univ}, so we follow it as the black hole acquires $R$-charge. The middle row of fig.~\ref{fig:harmonics} shows the two factors in $|Y_1|$ for the highest-weight harmonic $Y_1$, one on each sphere of the bundle base $S^2_1\times S^2_2$. Their product is maximal when both points are at their north poles and vanishes when either point is at its south pole. This mode thus localizes on both spheres and along the fibre. At fixed time, the horizon radius has one maximum and one minimum along the Reeb fibre above the pair of north poles.

For $r_K=1$, the spin-two and scalar onsets are each fourfold degenerate. We denote the four harmonics by $Y_{m_1,m_2}$, with $+$ and $-$ standing for $m_i=\tfrac12$ and $-\tfrac12$, respectively. The mode shown in fig.~\ref{fig:harmonics} is $Y_{+,+}$. Another choice, $(Y_{+,-}-Y_{-,+})/\sqrt{2}$, is a singlet under the diagonal $SU(2)$. Its amplitude on $S^2_1\times S^2_2$ depends only on the relative orientation of the two points and hence selects no preferred axis on either sphere. These two orientations have the same onset and growth rate within a given branch. Since they preserve different symmetries, any equilibrium phases emerging from them could nevertheless have different thermodynamic properties. An analogous distinction occurs for the fluxified and scalarized black branes, which have a common superconducting onset but different thermodynamics~\cite{flux}.\looseness=-1

We study the neutral dipole $(j_1,j_2,r_K)=(1,0,0)$, with $\lambda=12$, because it is the lowest harmonic for which localization leaves the Reeb circle unbroken. In the top row of fig.~\ref{fig:harmonics}, the horizon grows over the north pole of the first $S^2$ and shrinks over its south pole, while remaining uniformly smeared over the second $S^2$ and along the fibre. Exchanging the two spheres gives the $(0,1,0)$ dipole.

Finally, we study $(j_1,j_2,r_K)=(1,1,2)$, with $\lambda=21$, to ask whether increasing the black hole charge can change which spin-two mode appears first. At zero charge the larger Laplacian eigenvalue delays the onset to a smaller black hole. At finite charge, doubling $r_K$ doubles the rotational shift of the mode frequency at the same horizon angular velocity. The bottom row of fig.~\ref{fig:harmonics} shows the highest-weight harmonic $Y_2=Y_1^2$. The deformation is more concentrated around the same pair of north poles. At fixed time, the horizon radius has two maxima and two minima along the Reeb fibre above them.

We set $L=1$ in the ten-dimensional equations. The axion and dilaton are constant and the three-form field strengths vanish. In the convention of~\cite{BL}, $F_5$ is one quarter of the canonical type IIB five-form. The field equations are
\begin{equation}
 R_{MN}=\frac{1}{6}F_{MPQRS}F_N{}^{PQRS},\qquad
 \dd F_5=0,\qquad F_5=\star_{10}F_5 .
 \label{eq:locIIB}
\end{equation}
Let $v_3$ denote the volume form of the unit round metric $\dd\Omega_3^2$ on the boundary $S^3$. The ten-dimensional RN solution of~\eqref{eq:locIIB} is
\begin{equation}
 \begin{aligned}
 \dd\bar s_{10}^2 &=-F\dd t^2+\frac{\dd\rho^2}{F}+\rho^2\dd\Omega_3^2
      +\frac{\gamma_1+\gamma_2}{6}+\frac{(\eta+\Phi\dd t)^2}{9},\\
 \bar F_5 &=(1+\bar\star_{10})(v_3\wedge\bar K),\qquad
 \bar K=\rho^3\dd t\wedge\dd\rho+\frac{q}{12}(v_1+v_2).
 \end{aligned}
 \label{eq:locuplift}
\end{equation}
Here $\Phi(\rho)=-3q/\rho^2$ in the frame nonrotating at infinity, and $\bar\star_{10}$ is the Hodge dual of the background metric. The function $F$ is given in~\eqref{eq:rn}, and $q=-Q$ for our orientation of the fibre. The same charge that induces the rotation turns on an internal component of $\bar K$. Thus a deformation of the internal metric also changes the Hodge dual of the background flux.

The $SO(4)$ symmetry requires the $S^3$ at fixed $\rho$ to remain round, so only its radius $\mathfrak a$ can fluctuate. We denote by $x^a$ the time $t$, the radius $\rho$ and the five coordinates of $\T$, and by $K$ a two-form on these seven directions. The full metric and five-form in this sector take the form
\begin{equation}
 \dd s_{10}^2=g_{ab}\dd x^a\dd x^b+\mathfrak a^2\dd\Omega_3^2,
 \qquad F_5=(1+\star_{10})(v_3\wedge K).
 \label{eq:locfields}
\end{equation}
Here $\star_{10}$ is the Hodge dual defined by the full ten-dimensional metric, including its fluctuations. The barred operator $\bar\star_{10}$ in~\eqref{eq:locuplift} is defined by the RN background metric. In particular, writing $g_{10}=\bar g_{10}+\epsilon\,\delta g_{10}$ and $K=\bar K+\epsilon\,\delta K$, the coefficient of $\epsilon$ in the five-form is
\begin{equation}
 \delta F_5=(1+\bar\star_{10})(v_3\wedge\delta K)
       +(\delta\star_{10})(v_3\wedge\bar K).
 \label{eq:locdflux}
\end{equation}
Both terms enter $\dd\delta F_5=0$. The components proportional to $v_3$ give $\dd\delta K=0$.

We expand the perturbations in harmonics of $\T$. For the Reeb-neutral sector we take $Y=P_\ell(\cos\theta_1)$, where $P_\ell$ is a Legendre polynomial. For the two Reeb-charged sectors we choose the highest-weight representatives
\[
 Y_m=e^{im(\psi+\phi_1+\phi_2)/2}
      \left[\cos(\theta_1/2)\cos(\theta_2/2)\right]^m,\qquad r_K=m=1,2.
\]
For each choice of $Y$, the fractional change in the radius of the $S^3$ at fixed $\rho$ takes the form $\delta\mathfrak a/\rho=e^{-iwt}S(\rho)Y$. Components of the metric and five-form with internal indices require additional harmonics in the same representation. For example, for the neutral dipole $Y=\cos\theta_1$, the mixed components carry $\dd Y$ and $\star_1\dd Y$, where $\star_1$ is the Hodge dual on the first unit sphere. The internal metric contains the two sphere traces $Y\gamma_i$, and the internal two-form contains $Yv_i$. On the first unit $S^2$, the dipole $Y=\cos\theta_1$ obeys $D_aD_bY=-(\gamma_1)_{ab}Y$, where $D_a$ is the covariant derivative of $\gamma_1$. Its Hessian is therefore pure trace and supplies no independent traceless tensor harmonic in the metric ansatz.

The harmonic expansion closes at linear order even when the black hole rotates. The rotation is along the Reeb fibre and preserves the $SU(2)\times SU(2)\times U(1)$ isometry of both the background metric and the five-form in~\eqref{eq:locuplift}. The linearized equations therefore preserve $(j_1,j_2,r_K)$, and modes with different values of these quantum numbers decouple. Within a given sector the metric and five-form fluctuations couple, but only finitely many angular components of a tensor of fixed rank carry the specified spins and Reeb charge. For instance, the $m=2$ sector admits a traceless metric harmonic with two legs of the same helicity on one sphere. This harmonic is absent for $m=1$, where each spin is $1/2$.

To write the full expansion, we use the one-forms $e^A=(\dd t,\dd\rho,\eta+\Phi\dd t)$ along time, radius and fibre. The remaining four directions are horizontal, tangent to the two base spheres. We denote the horizontal one-form, symmetric tensor and two-form harmonics by $\mathcal V_\alpha$, $\mathcal T_\beta$ and $\mathcal P_\gamma$, respectively. Each harmonic in the sums has the same angular momentum projections $m_1$ and $m_2$ as $Y$ on the first and second spheres, respectively. For the highest-weight charged modes shown in fig.~\ref{fig:harmonics}, we also keep only harmonics even under interchange of the two spheres. With $\odot$ denoting the symmetric tensor product, the ansatz is
\begin{align}
 e^{iwt}\,\delta g_{10}={}&Y\big(H_{AB}e^A\odot e^B+2\rho^2 S\,\dd\Omega_3^2\big)
    +2\sum_\alpha V_{A\alpha}\,e^A\odot\mathcal V_\alpha
    +\sum_\beta C_\beta\,\mathcal T_\beta,\nonumber\\
 e^{iwt}\,\delta K={}&\tfrac12 Y K_{AB}\,e^A\wedge e^B
    +\sum_\alpha J_{A\alpha}\,e^A\wedge\mathcal V_\alpha
    +\sum_\gamma P_\gamma\,\mathcal P_\gamma .
 \label{eq:locmodeexp}
\end{align}
Repeated $A,B$ indices are summed. All coefficients depend only on $\rho$. The tensor $H_{AB}$ is symmetric and $K_{AB}$ is antisymmetric. We take the real part of the complete mode. Together,~\eqref{eq:locdflux} and~\eqref{eq:locmodeexp} specify the metric and self-dual five-form fluctuations.

As in appendix A.2 of~\cite{DSW}, the harmonic coefficients depend on the choice of coordinates. A diffeomorphism generated by $\xi$ shifts $\delta g_{10}$ by $\mathcal L_\xi\bar g_{10}$ and $\delta K$ by $\mathcal L_\xi\bar K=\dd(\iota_\xi\bar K)$. After fixing this freedom, we project the linearized Einstein and five-form equations~\eqref{eq:locIIB} onto the harmonics in~\eqref{eq:locmodeexp}. For each $(j_1,j_2,r_K)$ this gives a closed system of ordinary differential equations and constraints for the radial amplitudes. Appendix~\ref{app:ten} gives the explicit harmonic components and gauge conditions for the neutral sector (appendix~\ref{app:neutral}) and the charged sectors (appendix~\ref{app:charged}), together with the independent horizon and boundary data. Appendix~\ref{app:scalar} isolates the two scalar modes within the charged systems.

The amplitude $S(\rho)$ in~\eqref{eq:locmodeexp} gives the fractional change in the radius of the $S^3$ at fixed $\rho$. The horizon itself shifts from $\rho=h$ to $\rho_H=h+\epsilon\,\delta\rho_H$ in the chosen coordinates. Evaluating the radius at $\rho_H$ gives, in $L=1$ AdS units,
\[
 \mathfrak a(\rho_H)=h+\epsilon\,[\delta\mathfrak a(h)+\delta\rho_H]+O(\epsilon^2).
\]
A radial diffeomorphism shifts the two terms in brackets by opposite amounts, so their sum is independent of this choice. We seek a solution regular at the future horizon with all sources set to zero at the AdS boundary. A mode of nonzero Reeb charge acquires a phase along the fibre as the horizon rotates. Acting on $e^{-iwt}Y$ with the horizon generator gives $-iw_\chi e^{-iwt}Y$, where
\begin{equation}
 \chi=\partial_t+\Omega_H\partial_\psi,\qquad
 \Omega_H=-\Phi(h)=\frac{3q}{h^2},\qquad w_\chi=w-\tfrac12 r_K\Omega_H .
 \label{eq:synch}
\end{equation}
At onset the deformation is stationary in the horizon frame, $w_\chi=0$. A neutral dipole is then static also at the boundary, whereas a charged deformation rotates with the horizon. We follow the mode through the onset by allowing $w$ to be complex. It grows when $\im w>0$.

\begin{figure}[!htbp]
\centering\includegraphics[width=\linewidth]{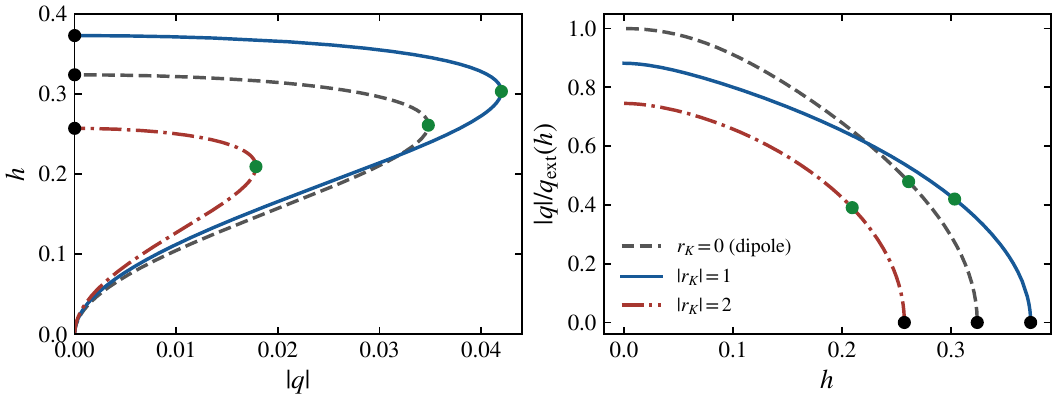}
\caption{Marginal spin-two localization modes. The left panel shows the two charged harmonics and the Reeb-neutral dipole in the $(|q|,h)$ plane. At fixed nonzero $|q|$ below the maximum of each curve there is an upper and a lower crossing. The right panel gives the same charges in units of the extremal value $q_{\rm ext}(h)=h^2\sqrt{1+2h^2}$. In both panels the black dots mark the localization thresholds of the uncharged black hole~\cite{univ}. The green dots mark the points where the upper and lower marginal radii merge for each harmonic.}\label{fig:locon}
\end{figure}

\subsection{Reeb-neutral spin-two localization}\label{sec:neutral}

We consider the axisymmetric representative $Y=P_\ell(\cos\theta_1)$, where $P_\ell$ is a Legendre polynomial. For the dipole $\ell=1$ the proper radius of the horizon $S^3$ varies as $Lh[1+\epsilon\cos\theta_1]$ at onset, with arbitrary infinitesimal $\epsilon$. For positive $\epsilon$ the horizon grows over the north pole of the first internal sphere and shrinks over its south pole. Every point of the second sphere and every point of the fibre above a given base point undergo the same fractional change (fig.~\ref{fig:harmonics}, top row). This picks an axis in the first $SU(2)$, leaving its azimuthal $U(1)$, the second $SU(2)$ and the Reeb circle intact.

We find the static normalizable mode and follow it in $(|q|,h)$, allowing the curve to turn in charge. This produces the dashed curve in fig.~\ref{fig:locon}. Its neutral endpoint (the black dot at $(|q|,h)=(0,0.32389)$ on the dashed curve) agrees with the $\lambda=12$ threshold of \cite{univ}. It also agrees with the $\ell=2$ threshold on $S^5$, which has the same eigenvalue \cite{BL,DSW}. Introducing a small charge has two effects. It lowers the upper critical radius and produces a lower critical radius on the same fixed-charge family. At $|q|=0.030$ the dipole grows between $h=0.21058$ and $h=0.29634$ and damps on either side (fig.~\ref{fig:locgrowth}). The two marginal solutions merge at $|q|\simeq0.034790$, marked by the green dot on the dashed curve in fig.~\ref{fig:locon}. The higher Reeb-neutral harmonics we studied, $\ell=2,3,4$, require smaller black holes and have smaller maximum charges (see table~\ref{tab:higher} in appendix~\ref{app:neutral}).

\subsection{Spin-two localization with unit Reeb charge}\label{sec:one}

For $(j_1,j_2,r_K)=(\tfrac12,\tfrac12,1)$, a highest-weight representative is
\begin{equation}
 Y_1=\cos(\theta_1/2)\cos(\theta_2/2)\,
 e^{i(\psi+\phi_1+\phi_2)/2}.
 \label{eq:yone}
\end{equation}
The physical deformation is the real part of $e^{-iwt}Y_1$ times its horizon amplitude. Its envelope peaks over the north poles of both base spheres and vanishes at the south pole of either sphere (fig.~\ref{fig:harmonics}, middle row). Wherever the envelope is nonzero, a shift of $2\pi$ along the fibre exchanges a bulge with a depression. A boundary observer sees this pattern rotate already at onset, with $w=\Omega_H/2$. Taking the complex conjugate of the perturbation replaces $Y_1$ by $Y_1^*$, with Reeb charge $r_K=-1$, and $w$ by $-w^*$. The two modes describe the same real deformation of the horizon and have the same growth rate $\operatorname{Im}w$.

The solid blue curve in fig.~\ref{fig:locon} gives the marginal radii of this mode. Its neutral endpoint (the black dot at $(|q|,h)=(0,0.37286)$ in the left panel) is the first localization threshold of the uncharged black hole~\cite{univ}. The green dot marks the charge $q_{\rm L}\simeq0.041979$ at which the two marginal radii merge, at $h\simeq0.30314$. For $0<|q|<q_{\rm L}$, a vertical line at fixed $|q|$ intersects the blue curve twice. As the black hole becomes smaller, the mode first becomes unstable at the upper crossing and returns to damping at the lower crossing. Of the spin-two modes we studied, this mode has both the largest upper critical radius and the largest maximum charge. The right panel of fig.~\ref{fig:locon} shows the same thresholds with the charge expressed in units of $q_{\rm ext}(h)$.

We identify the two crossings independently from the poles of the spin-two susceptibility (see appendix~\ref{app:charged}). To compute it, we turn on a spin-two source in the same $\T$ harmonic, set all other sources to zero, and take the ratio of the normalizable spin-two response to its source. At $|q|=0.015$, the poles occur at $h=0.36910$ and $h=0.14033$. At both radii the source-free mode has $w=\Omega_H/2$, and between them it grows (fig.~\ref{fig:locgrowth}, right panel). At $|q|=0.030$, the mode starts growing at $h=0.35502$ and returns to damping at $h=0.21396$ (fig.~\ref{fig:locgrowth}, left panel). Thus it becomes unstable before the Reeb-neutral dipole and returns to damping while the dipole is still unstable. At each marginal radius the charged mode is stationary in the frame rotating with the horizon. Imposing $w=0$ in the boundary frame would miss its onset.

\subsection{Spin-two localization with double Reeb charge}\label{sec:two}

Increasing the Reeb charge increases both the contribution of the horizon rotation to the onset frequency, $w=r_K\Omega_H/2$, and the angular gradient energy density of the perturbation. To see which effect determines the ordering of the instabilities, we study the harmonic with $(j_1,j_2,r_K)=(1,1,2)$ and $\lambda=21$. Symmetrizing the product of two spin-$\tfrac12$ representations in each $SU(2)$ factor gives $j_1=j_2=1$. The corresponding highest-weight representative is $Y_2=Y_1^2$, manifestly invariant under interchange of the two spheres. The envelope is therefore more concentrated near the north poles of the two base spheres than for $Y_1$ (fig.~\ref{fig:harmonics}, bottom row). Along the $4\pi$-periodic Reeb fibre the deformation repeats twice, so a shift of $2\pi$ leaves the perturbed horizon invariant. At onset $w=\Omega_H$.

\begin{figure}[!htbp]
\centering\includegraphics[width=\linewidth]{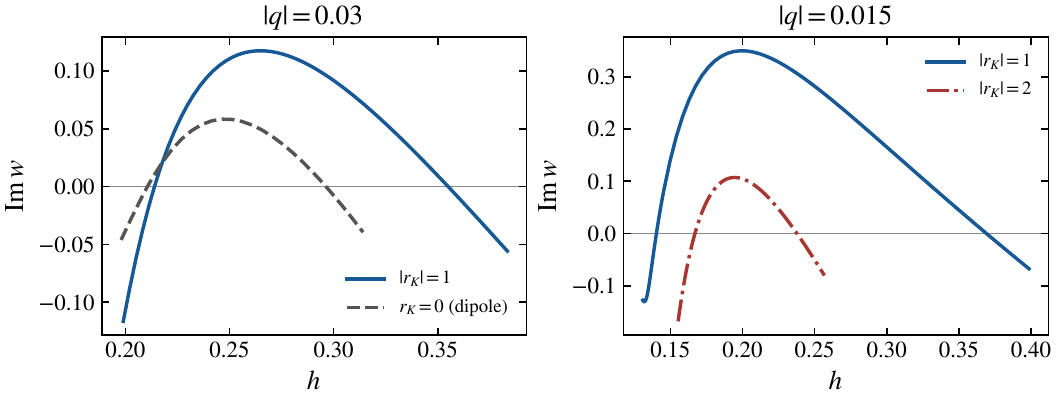}
\caption{Growth and damping of the spin-two localization modes at fixed charge, in boundary-radius units $w=\omega_{\rm phys} L_3$. The black hole mass decreases from right to left. At $|q|=0.030$ the lowest charged mode starts growing before the neutral dipole, and returns to damping while the dipole still grows. At $|q|=0.015$, the unstable interval of the $|r_K|=2$ mode lies entirely within that of the $|r_K|=1$ mode.}\label{fig:locgrowth}
\end{figure}

The metric perturbation now allows a deformation of the shape of each base sphere. Locally, it stretches one tangent direction and contracts the perpendicular direction by the same fraction, preserving the area element to linear order. This is the traceless part of the metric perturbation with both indices on the same sphere. To see why it occurs for $Y_2$, recall that each angular index of the same helicity lowers the weight on that sphere by one unit. For $Y_2$, two such steps take the weight from $+1$ through $0$ to $-1$, all within the spin-one representation. For $Y_1$, the spin-$\tfrac12$ representation allows only one step. Since we consider perturbations even under interchange of the two spheres, the sum of their traceless deformations enters the metric with a single additional radial amplitude $U_g(\rho)$ (see appendix~\ref{app:charged}).

The red dash-dotted curve in fig.~\ref{fig:locon} gives the marginal radii of this mode. Its neutral endpoint (the black dot at $(|q|,h)=(0,0.25704)$ in the left panel) agrees with the uncharged threshold of~\cite{univ}. The two marginal radii merge at the green dot, at $|q|\simeq0.017835$ and $h\simeq0.20924$. Even the largest onset radius of this mode, $h=0.25704$, lies below the radius $h\simeq0.30314$ at which the two $|r_K|=1$ onsets merge. Thus, among the spin-two modes, the $|r_K|=1$ mode becomes unstable first as the black hole is made smaller at fixed charge. At $|q|=0.015$, the $|r_K|=2$ mode grows only for $0.16703<h<0.23776$, an interval entirely inside the unstable interval of the $|r_K|=1$ mode (fig.~\ref{fig:locgrowth}, right panel).

\subsection{Scalar localization with \texorpdfstring{$\Delta=3/2$}{Delta = 3/2}}\label{sec:delta15}

We consider again the harmonic $Y_1$ in~\eqref{eq:yone}. In section~\ref{sec:one} we followed the spin-two mode of dimension $11/2$. We now look for a pole in the susceptibility of the chiral primary $\tr(A_iB_j)$, of dimension $3/2$ and $R$-charge one. It transforms in the $(\mathbf 2,\mathbf 2)$ of $SU(2)\times SU(2)$. The two instabilities have the same angular profile on $\T$ (fig.~\ref{fig:harmonics}, middle row).

The light scalar decouples from the remaining fluctuations even at finite $R$-charge (appendix~\ref{app:scalar}). In the frame nonrotating at infinity its wave function is $e^{-iwt}Y_1 Z(\rho)$, with
\begin{equation}
 \frac{1}{\rho^3}(\rho^3 F Z')'
 +\left[\frac{(w-3q/(2\rho^2))^2}{F}+\frac{15}{4}\right]Z=0 .
 \label{eq:light}
\end{equation}
We give the ten-dimensional metric and five-form perturbations in~\eqref{eq:scalar-lift} of appendix~\ref{app:scalar}. The boundary expansion is
\begin{equation}
 Z(\rho)=\frac{a}{\rho^{3/2}}+\frac{j}{\rho^{5/2}}+O(\rho^{-7/2}) .
 \label{eq:light-uv}
\end{equation}
In the alternative quantization required by supersymmetry~\cite{KWalt}, $j$ is the source and $a$ determines the expectation value of $\tr(A_iB_j)$. We impose the ingoing condition with frequency $w_\chi=w-\Omega_H/2$. At synchronization, a pole of $a/j$ signals a regular solution with $j=0$ and $a\ne0$.

To see explicitly what localizes, let $X_h$ be the horizon value of the regular ingoing amplitude defined in~\eqref{eq:scalar-phase}. At onset the proper radius of the round three-sphere on a horizon cross section, above a point of $\T$, is
\begin{equation}
 \mathfrak a_H=Lh\left[1-\frac{\epsilon}{10}
 \re\!\left(X_h e^{-iwv}Y_1\right)\right]+O(\epsilon^2).
 \label{eq:light-radius}
\end{equation}
Here $Y_1$ is evaluated at the ingoing fibre angle $\psi_{\rm in}$ and $v$ is ingoing time. The pattern rotates with the horizon. The arbitrary overall phase of $X_h$ fixes the position of the maximum along the fibre.

Unlike the spin-two mode of section~\ref{sec:one}, this scalar has no onset on the uncharged black hole. Indeed, at $q=w=0$, setting $U=\rho^{3/2}Z$ in~\eqref{eq:light} gives
\begin{equation}
 (FU')'-\left(\frac{3}{4\rho^2}+\frac{9M}{4\rho^4}\right)U=0 .
 \label{eq:light-neutral}
\end{equation}
The boundary term $U^*FU'$ vanishes at the regular horizon and at infinity, where $FU'\to-j=0$. Multiplication by $U^*$ and integration from $h$ to infinity therefore imply $U=0$.\footnote{It is important here that the black hole is uncharged. As emphasized in~\cite{HHHneutral,DenefHartnoll}, even a neutral scalar can destabilize a near-extremal charged black brane. Indeed, in our black-brane limit the AdS$_2$ radius of the extremal near-horizon geometry is $L_2=L/\sqrt{12}$. Thus, even in the absence of the coupling to the graviphoton, the light scalar violates the AdS$_2$ Breitenlohner--Freedman bound, $m^2L_2^2=-5/16<-1/4$.}

\begin{figure}[tb]
\centering\includegraphics[width=\linewidth]{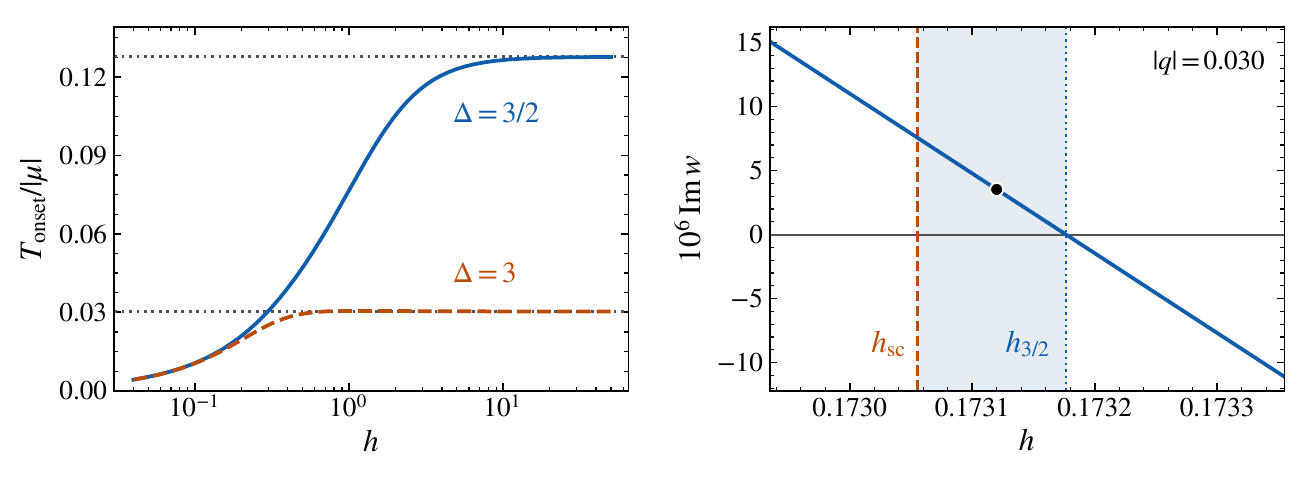}
\caption{Scalar localization. The left panel shows the nodeless onsets for $\Delta=3/2$ (solid) and $\Delta=3$ (dashed) as functions of the horizon radius. The dotted lines give the black-brane limits for $\Delta=3/2$ (see eq.~\eqref{eq:light-planar}) and $\Delta=3$ (see eq.~(1.2) of~\cite{flux}). The right panel shows the growth and damping of the $\Delta=3/2$ mode. The black hole mass decreases from right to left. At $|q|=0.030$, the shaded interval extends from $h_{\rm sc}$ (orange dashed line, see eq.~\eqref{eq:chiral}) to $h_{3/2}$ (blue dotted line). The black dot is an independent calculation with the coupled ten-dimensional equations (see appendix~\ref{app:numchecks}).}\label{fig:scalarloc}
\end{figure}

The left panel of fig.~\ref{fig:scalarloc} shows the temperature $T_{\rm loc}^{(3/2)}$ at the nodeless onset. As we decompactify the boundary sphere we find
\begin{equation}
 \lim_{h\to\infty}\frac{T_{\rm loc}^{(3/2)}}{|\mu|}\simeq 0.127677 .
 \label{eq:light-planar}
\end{equation}
This result agrees, within the graphical accuracy of fig.~2 of~\cite{Aprile}, with the onset of condensation of the dimension-$3/2$ operator in the five-dimensional effective model proposed there. Solving~\eqref{eq:light} directly in the black-brane limit gives $|q|/h^3\simeq0.653551$ at onset, reproducing~\eqref{eq:light-planar}. This is well above $T_{\rm sc}/|\mu|\simeq0.030338$, as anticipated in~\cite{GHPT}. Recall that the chemical potential conjugate to conventional $R$-charge is $\mu/2$ in our notation.

At fixed charge the two onsets can be very close. At $|q|=0.030$ the $\Delta=3/2$ mode starts growing at $h_{3/2}\simeq0.17317663$, before the dimension-three modes at $h_{\rm sc}\simeq0.17305554$. At $h=0.17312$, between the two thresholds, we find $\im w\simeq3.5305\times10^{-6}$ (fig.~\ref{fig:scalarloc}, right panel). Both inequalities in~\eqref{eq:th-positive} hold. Thus the homogeneous RN black hole already has a growing localization mode while its full fixed-volume energy Hessian is positive definite.

We followed this quasinormal mode at twelve charges ranging from $|q|=0.015$ to $1000$. In each scan it was damped above $h_{3/2}$ and grew below it, down to the smallest radius sampled, $h=h_e+0.01(h_{3/2}-h_e)$. We found no second crossing in this interval. In appendix~\ref{app:scalar-order} we prove that the instability persists throughout $h_e<h<h_{3/2}$.

\subsection{Scalar localization with \texorpdfstring{$\Delta=3$}{Delta = 3}}\label{sec:delta3}

The harmonic $Y_2=Y_1^2$ of section~\ref{sec:two} also supports the scalar dual to $\tr(A_iB_jA_kB_l)_{\rm sym}$. This chiral primary has dimension three, carries $R$-charge two and transforms in the $(\mathbf 3,\mathbf 3)$ of $SU(2)\times SU(2)$. Its highest-weight component gives the deformation in the bottom row of fig.~\ref{fig:harmonics}. At onset $w=\Omega_H$ and
\begin{equation}
 \mathfrak a_H=Lh\left[1-\frac{\epsilon}{4}
  \re\!\left(X_h e^{-iwv}Y_2\right)\right]+O(\epsilon^2).
 \label{eq:three-radius}
\end{equation}
As shown in appendix~\ref{app:scalar}, the $\Delta=3$ scalar, like its $\Delta=3/2$ counterpart, decouples from the remaining ten-dimensional fluctuations even at finite $R$-charge. The traceless deformation of the two base spheres allowed in this harmonic vanishes for the scalar, $U_g=0$. The reconstruction~\eqref{eq:scalar-lift} now gives
\begin{equation}
 \frac{1}{\rho^3}(\rho^3 F Z')'
 +\left[\frac{(w-3q/\rho^2)^2}{F}+3\right]Z=0 .
 \label{eq:three}
\end{equation}
We impose the ingoing condition at frequency $w_\chi=w-\Omega_H$ and set the coefficient of $1/\rho$ to zero at the boundary.

There is an exact relation to the singlets of section~\ref{sec:sc}. Since $q=-Q$, eqs.~\eqref{eq:rn} and~\eqref{eq:synch} give
\begin{equation}
 w-\frac{3q}{\rho^2}=w_\chi-\cA_t(\rho).
 \label{eq:three-shift}
\end{equation}
Consequently $Z^*$ solves~\eqref{eq:chiral} at singlet frequency $-w_\chi^*$. Complex conjugation maps the ingoing solution to the ingoing solution at this frequency and preserves the source-free condition. This identifies the entire homogeneous quasinormal spectra up to the frame change and charge conjugation. In particular the onset and growth rate in fig.~\ref{fig:chiral} apply without change at every horizon radius, including in the black-brane limit.

At the common onset we therefore have two complex singlet amplitudes and nine complex nonsinglet amplitudes, counting each charge-conjugate pair once. Only the latter localize the horizon on $\T$. The degeneracy of the linear problem leaves open which combination of these order parameters is thermodynamically preferred.

As for the $\Delta=3/2$ scalar, the $\Delta=3$ scalar localization instability persists as the black hole approaches extremality at fixed $R$-charge (see appendix~\ref{app:scalar-order}).

\section{Conclusions}\label{sec:conc}

A spherical Reissner--Nordstr\"om black hole on the conifold becomes classically unstable at a temperature parametrically above the scale at which quantum corrections to its near-extremal thermodynamics become important. As we lower the mass at fixed nonzero $R$-charge, the first instability we find localizes the horizon on $\T$. At fixed $\mathcal Q_R/c$ its onset temperature satisfies $T L_3=O(N^0)$, whereas $T_{\rm break}L_3=O(N^{-2})$ (see eq.~\eqref{eq:tbreak}). We assume throughout that the horizon remains large in string units. For a small near-extremal black hole this requires $\ell_s/L\ll h_e\ll1$, where $\ell_s$ is the string length.

We determined the onsets and growth rates of both spin-two and scalar localization instabilities directly from the ten-dimensional equations of type IIB supergravity. To our knowledge, this is the first calculation of spin-two localization instabilities at nonzero $R$-charge in any type IIB compactification, and the first direct ten-dimensional derivation of scalar localization instabilities of spherical $R$-charged black holes. Both classes of instabilities break the $SU(2)\times SU(2)$ flavor symmetry. Consequently, a stability analysis restricted to the CF truncation would miss the leading instability at every charge we studied.

The two leading instabilities have the same angular dependence on $\T$. Their order parameters both transform in the $(\mathbf 2,\mathbf 2)$ of $SU(2)\times SU(2)$ and carry unit $R$-charge. At small charge the order parameter is a spin-two operator of dimension $11/2$. At larger charge it is the chiral primary $\tr(A_iB_j)$ of dimension $3/2$. Both break the flavor symmetry while preserving the spatial $SO(4)$ symmetry of the boundary state. The spin-two localization instabilities persist at zero charge and disappear upon decompactification of the boundary sphere. At fixed nonzero $R$-charge, they exist only over a finite interval of black hole masses. Scalar localization instabilities require a nonzero $R$-charge and survive in the black-brane limit. We prove in appendix~\ref{app:scalar-order} that once either scalar localization instability sets in, it persists all the way to extremality.

\begin{figure}[!htbp]
\centering\includegraphics[width=\linewidth]{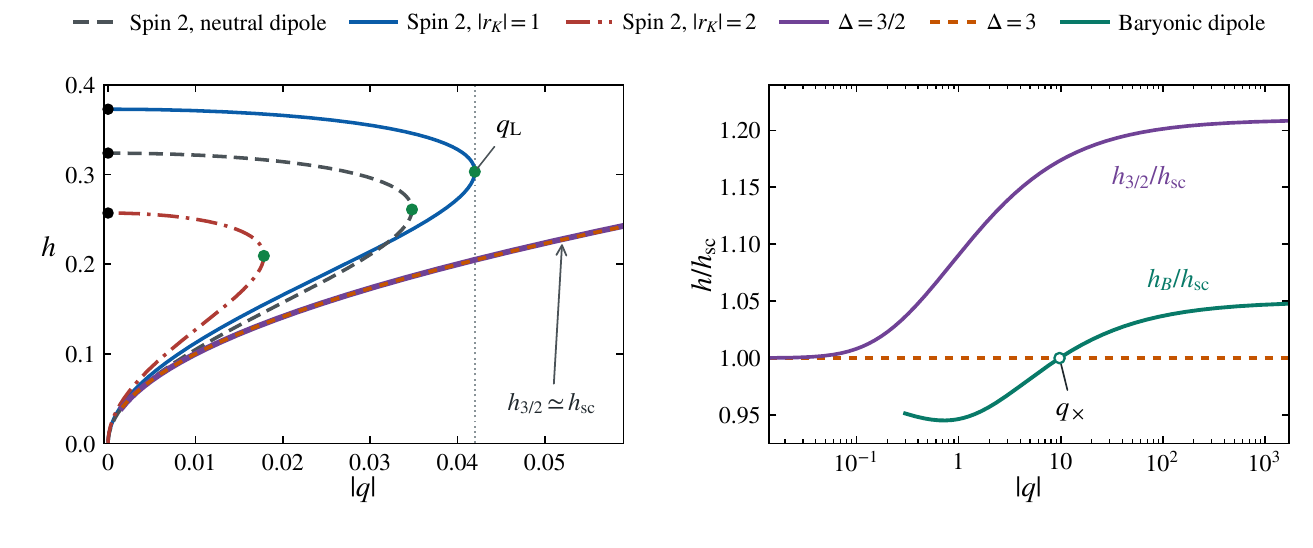}
\caption{Onsets along the homogeneous RN family. At fixed $|q|$ the mass decreases from top to bottom. The left panel shows spin-two localization in the three harmonics of fig.~\ref{fig:locon} and the two distinct scalar thresholds $h_{3/2}$ and $h_{\rm sc}$. Although nearly indistinguishable on this scale, they satisfy $h_{3/2}>h_{\rm sc}$ at every nonzero charge studied (see the right panel). The black dots mark the uncharged onsets and the green dots mark the mergers of the two marginal radii for each spin-two mode. The vertical line marks the largest charge $q_{\rm L}$ reached by these modes. The right panel shows the light scalar and baryonic dipole radii $h_{3/2}$ and $h_B$ in units of the common $\Delta=3$ onset radius $h_{\rm sc}$. We display $h_B$ only where the onset could be resolved numerically (see appendix~\ref{app:betti-checks}). The circle marks the exchange of order between the baryonic dipole and the $\Delta=3$ modes.}\label{fig:order}
\end{figure}

The change in the leading instability has a simple origin (fig.~\ref{fig:order}). As $|q|$ approaches $q_{\rm L}\simeq0.04198$ from below, the two marginal radii of the $|r_K|=1$ spin-two mode merge at $h\simeq0.30314$. The light scalar threshold is still well below this radius, at $h\simeq0.20482$. As the interval of spin-two growth closes, the radius of the first instability among the modes studied here therefore drops discontinuously at $q_{\rm L}$.

If we compare only spin-two localization and $SU(2)\times SU(2)$ singlet superconductivity, the leading instability changes from localization to superconductivity at $q_{\rm L}$. Including scalar localization changes this conclusion. As we prove in appendix~\ref{app:scalar-order}, at any fixed nonzero $R$-charge the $\Delta=3/2$ scalar reaches its threshold before either singlet superconductivity or baryonic charge clumping sets in. The ordering is strict even where the two scalar thresholds nearly coincide. All subsequent onsets refer to the continuation of the homogeneous RN solution past its first instability.

At small nonzero charge the RN solution first loses stability against localization, then regains it, and finally loses it again as its mass continues to decrease.

\begin{figure}[!htbp]
\centering\includegraphics[width=\linewidth]{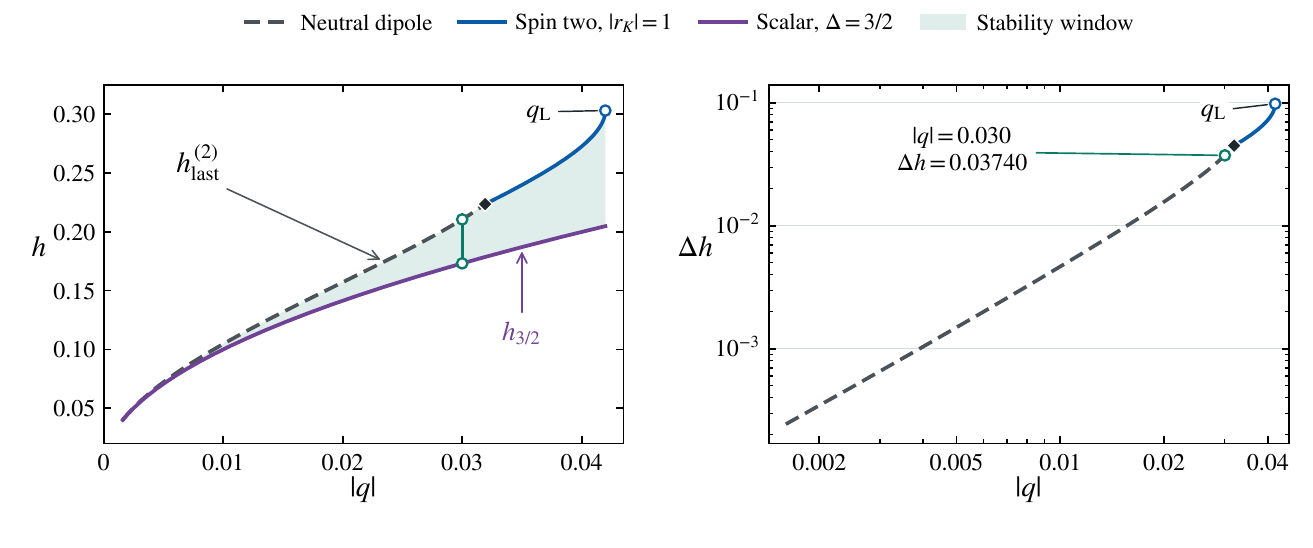}
\caption{The shaded interval in the left panel is stable against the localization modes studied here. As the mass decreases at fixed $|q|$, the last growing spin-two mode returns to damping at $h_{\rm last}^{(2)}$ and scalar localization sets in at $h_{3/2}$. The right panel shows the width $\Delta h=h_{\rm last}^{(2)}-h_{3/2}$. The diamond marks the exchange of the two spin-two modes at the upper edge of the interval. Open circles at $q_{\rm L}$ indicate the limit from below.}\label{fig:locscgap}
\end{figure}

For the uncharged black hole the spin-two instability persists down to arbitrarily small radii~\cite{BL,univ}. At nonzero charge each of the unstable spin-two modes of fig.~\ref{fig:order} returns to damping. For $|q|\lesssim0.03192$ the last mode to return to damping is the neutral dipole. For larger charges below $q_{\rm L}$, it is the $|r_K|=1$ mode. A finite interval then separates the disappearance of spin-two localization from the onset of scalar localization (fig.~\ref{fig:locscgap}). At $|q|=0.030$, for example, this interval extends from $h\simeq0.21058$ down to $h\simeq0.17318$.

Neither edge of this interval coincides with a change in local thermodynamic stability (see appendices~\ref{app:thermohessian} and~\ref{app:numchecks}). When the last spin-two mode returns to damping, the energy Hessian at fixed volume still has a negative eigenvalue. At the onset of scalar localization the Hessian is positive definite and remains so as the scalar starts to grow. A variation of the entropy and conserved charges cannot probe the cost of developing a flavor nonsinglet condensate.

The connection is more direct for baryonic charge clumping. We proved in appendix~\ref{app:betti-checks} that clumping requires a negative inverse baryonic susceptibility $K_B$. On a sphere, even the longest-wavelength fluctuation of the baryon density at fixed total baryon number has a nonvanishing gradient energy density. As a result the homogeneous state remains stable against clumping over a finite interval beyond $K_B=0$. For a black brane arbitrarily long wavelengths are available, and a negative inverse susceptibility leads to charge clumping through negative diffusion~\cite{GIKS,BuchelCritical}. Our bound also explains the separation between the thermodynamic and dynamical thresholds of the equal-charge STU black hole~\cite{STU} (see appendix~\ref{app:thermostu}). At $|q|=q_\times\simeq9.713$ the baryonic dipole and the singlet superconducting modes exchange order (fig.~\ref{fig:order}, right panel). At larger charges clumping precedes singlet superconductivity, as in the planar $\mathcal N=4$ plasma~\cite{BuchelGIKSrelevance}. In either ordering the light scalar is already unstable.

The $\Delta=3$ threshold is shared by fluxification, scalarization and scalar localization. The first two preserve the flavor symmetry and the third breaks it. Their homogeneous quasinormal spectra agree after accounting for the choice of frame and charge conjugation (see section~\ref{sec:delta3}). The degeneracy is lifted by nonlinear effects even between the two singlet phases in the black-brane limit~\cite{flux}.

The common pattern of scalar localization instabilities for $\Delta=3/2$ and $\Delta=3$, together with the remarkably simple form of their decoupled fluctuation equations, motivates the following conjecture. We consider the tower of chiral primaries $\cO_k=\tr\big((AB)^k\big)_{\rm sym}$ of $R$-charge $k$ and dimension $\Delta_k=3k/2$~\cite{KW,KKops,KK}. We conjecture that the $SO(4)$-invariant fluctuation dual to each $\cO_k$ decouples on the spherical RN background and obeys
\begin{equation}
 \frac{1}{\rho^3}(\rho^3F Z_k')'
 +\left[\frac{(w-3kq/(2\rho^2))^2}{F}
       -\Delta_k(\Delta_k-4)\right] Z_k=0 .
 \label{eq:tower}
\end{equation}
Appendix~\ref{app:scalar} establishes this result for $k=1,2$. For higher $k$ the vacuum spectrum alone cannot exclude mixing with other fields or additional couplings to the background electric field.

The instabilities studied here can lead to equilibrium phases with qualitatively different spatial symmetries. Fluxification and scalarization preserve the spatial homogeneity of the boundary state, as do the corresponding ordered phases of the KW plasma on flat space~\cite{flux}. Likewise, localization of the horizon on $\T$ can spontaneously break the flavor symmetry while preserving the $SO(4)$ isometry of the boundary sphere. Baryonic charge clumping, on the other hand, can lead to spatially modulated phases of the KW plasma. An example of such a phase resulting from a charge transport instability was recently constructed in $\mathcal N=4$ SYM at finite $R$-charge density~\cite{BuchelStriped}.

For fluxification and scalarization, the positive contribution of angular gradients to the quadratic form ensures that the homogeneous mode becomes unstable first (appendix~\ref{app:chiral-checks}). We also exclude instabilities in the sector of transverse traceless tensor harmonics on the boundary $S^3$ (appendix~\ref{app:s3tensor}). For scalar and vector harmonics on $S^3$ with nontrivial quantum numbers on $\T$, additional metric and five-form fluctuations can mix within each harmonic sector. Could an instability that spontaneously breaks both spatial and flavor symmetries be the first encountered as the black hole mass is reduced at fixed $R$-charge? Addressing this question would be an interesting direction for future work.

Which phase ultimately replaces the unstable RN black hole? The first linear instability identifies an order parameter, but leaves the equilibrium phase undetermined. Other internal harmonics, including $(1,1,0)$ and $(\tfrac32,\tfrac12,1)$~\cite{univ}, may also compete at finite charge. To decide whether the macroscopic entropy of the extremal RN black hole survives in equilibrium, one must construct the competing nonlinear solutions, compare their entropies at fixed energy and conserved charges, and follow the dominant phase to low temperature.

\acknowledgments
I would like to thank Olha Buchel for her suggestions that improved
fig.~\ref{fig:harmonics}. This work was supported by the Natural Sciences
and Engineering Research Council of Canada (NSERC).

\section*{Statement on AI use}

The idea behind this case study was expressed by the author in~\cite{flux}.
A classical instability can set in before a charged black hole reaches the
near-extremal regime where quantum effects become important. The author emphasized
this point in his talk
\href{https://scgp.stonybrook.edu/video_portal/video.php?id=7076}{\emph{Instabilities of near-extremal black branes}}
at the Simons Center for Geometry and Physics, Stony Brook University, on
May 13, 2025. The analysis presented here is a natural extension of the
author's earlier work~\cite{flux,baryon,STU}. In particular, the author
proposed extending the localization calculations of~\cite{BL,univ} to black
holes carrying $R$-charge.

The author made extensive use of a locally contextualized ChatGPT model,
``Ashley,'' as a glorified calculator. The author specified what to compute
and how to compute it. The author independently checked all of Ashley's numerical work
with two less glorified calculators, Maple and Wolfram Mathematica. Ashley
had access to the author's library of analytical calculations and numerical
work accumulated over the years in the course of writing the papers cited
here. Ashley also prepared the first draft of the manuscript following the
author's detailed outline. Multiple substantive revisions by the author were necessary
because Ashley is still learning how to communicate the results.

In discussions about the novelty of this work, Ashley pointed out to the
author that John McGreevy had already emphasized in his 2015 TASI
lectures~\cite{McGreevyTASI} that a charged AdS black brane can become
classically unstable before it reaches extremality. Examples he gave were
a superconducting instability and the spontaneous breaking of translation
symmetry. The author was unaware of McGreevy's remarks before this discussion.

\appendix
\section{Five-dimensional fluctuation problems}\label{app:five}

\subsection{Superconducting modes}\label{app:chiral-checks}

The part of the CF potential~\eqref{eq:cf-potential} quadratic in the flux fluctuations at the KW vacuum is
\[
 9(|b^\Omega|^2+|c^\Omega|^2)+24\,\im(b^\Omega(c^\Omega)^*)
 =-\tfrac32|b^\Omega-i c^\Omega|^2+\tfrac{21}{2}|b^\Omega+i c^\Omega|^2 .
\]
The same factor of $1/2$ multiplies each kinetic term in this basis. The light and heavy masses are therefore $-3$ and $21$. For the geometric deformation the kinetic term is $-(\partial\tau)^2-\sinh^2\tau\,(\dd\theta-\cA)^2$. Expanding in Cartesian fields $\re(\tau e^{i\theta})$, $\im(\tau e^{i\theta})$ gives the same light charged scalar as in the flux sector. In particular both Cartesian components must be retained at finite frequency. The complex-conjugate charge sector obeys \eqref{eq:chiral} with $\cA_t\to-\cA_t$ and has frequencies $-w^*$.

Regularity of the static solution of~\eqref{eq:chiral} at a nonextremal horizon fixes $Z'(h)=-3Z(h)/F'(h)$. We may therefore set $Z(h)=1$ and read off the source $J$ and response $V$ from the boundary expansion in section~\ref{sec:sc}. Changing the subtraction scale adds a local term to $V/J$ and leaves the onset unchanged.

For a source-free mode with $\im w>0$, the boundary terms vanish when we integrate~\eqref{eq:chiral} against $\rho^3Z^*$. Taking the imaginary part gives
\[
 \re w=-\frac{\int_h^\infty \rho^3\cA_t|Z|^2\,\dd\rho/F}
                  {\int_h^\infty \rho^3|Z|^2\,\dd\rho/F}.
\]
This identity gives an independent check on the growing superconducting modes. For $\nu>0$, the potential $\cA_t$ increases from zero at the horizon to $\nu$ at the boundary, so that $-\nu<\re w<0$ in the gauge $\cA_t(h)=0$.

We now allow the condensate to vary over the boundary sphere. For a perturbation $e^{-iwt}Z(\rho)Y_n(\Omega)$, with $-\nabla^2_{S^3}Y_n=n(n+2)Y_n$ on the unit $S^3$, the quadratic Lagrangian of section~\ref{sec:sc} gives
\begin{equation}
 \frac{1}{\rho^3}(\rho^3 F Z')'
 +\left[\frac{(w+\cA_t)^2}{F}+3-\frac{n(n+2)}{\rho^2}\right]Z=0 .
 \label{eq:sc-angular}
\end{equation}
The static quadratic form is
\begin{align}
 \mathcal I_{3,n}[Z]
 &=\int_h^\infty\!\dd\rho\,\rho^3
 \left[F|Z'|^2+\left(\frac{n(n+2)}{\rho^2}-3-\frac{\cA_t^2}{F}\right)|Z|^2\right]\nonumber\\
 &=\mathcal I_{3,0}[Z]+n(n+2)\int_h^\infty\!\dd\rho\,\rho\,|Z|^2 .
 \label{eq:sc-angular-form}
\end{align}
Here $\mathcal I_{3,0}$ is the $d=3$ form in~\eqref{eq:ord-form}, with squares replaced by absolute squares for complex $Z$. The surface term vanishes provided $Z=O(\rho^{-3})$ at infinity and $Z$ is bounded at the horizon.

For real $w$ the radial flux $\rho^3 F\,\im(Z^* Z')$ is conserved. It vanishes at the AdS boundary for a source-free solution and is proportional to $-w$ at the future horizon for an ingoing wave. Thus a marginal mode has $w=0$ and $\mathcal I_{3,n}[Z]=0$. For $\im w>0$ the angular term leaves the identity for $\re w$ above unchanged. Using it in the real part of the integrated equation gives
\begin{equation}
 \mathcal I_{3,n}[Z]=- |w|^2\int_h^\infty\!\dd\rho\,\frac{\rho^3}{F}|Z|^2<0 .
 \label{eq:angular-growth}
\end{equation}

At fixed nonzero $Q$, we denote the horizon radius at the homogeneous onset by $h_{\rm sc}$. At this radius let $f$ be the positive nodeless static solution of~\eqref{eq:chiral}. Substituting $Z=fv$ and integrating by parts gives
\[
 \mathcal I_{3,0}[Z]\big|_{h=h_{\rm sc}}
 =\int_{h_{\rm sc}}^\infty\!\dd\rho\,\rho^3 F f^2 |v'|^2\geq0 .
\]
To compare larger black holes at the same $Q$, we hold $Z$ fixed as a function of $s=\rho/h$. Using~\eqref{eq:rn} we obtain
\begin{align*}
 \frac{\mathcal I_{3,0}[Z]}{h^2}
 &=\int_1^\infty\!\dd s\,s^3\left[
 (1-s^{-2})\left(1-\frac{Q^2}{h^4s^2}\right)|\partial_s Z|^2
 -\frac{9Q^2(1-s^{-2})^2}{h^2 F(hs)}|Z|^2\right]+h^2\mathcal J[Z],\\
 F(hs)&=(1-s^{-2})\left(1-\frac{Q^2}{h^4s^2}\right)+h^2(s^2-s^{-2}) .
\end{align*}
Both coefficients in the integral increase with $h$. The remaining term is positive since
\begin{equation}
 \begin{aligned}
 \mathcal J[Z]&=\int_1^\infty\!\dd s\,s^3\left[(s^2-s^{-2})|\partial_s Z|^2-3|Z|^2\right]\\
 &=\int_1^\infty\!\dd s\,s^3\left[(s^2-s^{-2})
 \left|\partial_s Z+\frac{3Z}{s}\right|^2+\frac{9}{s^4}|Z|^2\right] .
 \end{aligned}
 \label{eq:sc-square}
\end{equation}
The surface term $3(s^4-1)|Z|^2$ vanishes at both ends. Thus $\mathcal I_{3,0}\geq0$ for $h\geq h_{\rm sc}$. By~\eqref{eq:sc-angular-form} every $n\geq1$ then gives a strictly positive form, excluding both marginal and growing modes. The first unstable mode is therefore homogeneous for both fluxification and scalarization.

\subsection{Baryonic modes on the sphere}\label{app:betti-checks}

For the baryonic sector we set $H=\dd B$ and $F_R=\dd\cA$. We use component contractions $H^2=H_{\mu\nu}H^{\mu\nu}$ and $F_R^2=F_{R\,\mu\nu}F_R^{\mu\nu}$. The Chern--Simons term in~\eqref{eq:th-action} does not contribute to the longitudinal fluctuations considered here. We write the part of the CF Lagrangian quadratic in the exchange-odd fields $B$ and $W$ as
\begin{equation}
 \mathcal L_{\rm odd}=-\tfrac12 H^2-4(\partial W)^2+16W^2
 -\tfrac43 W F_R^{\mu\nu}H_{\mu\nu}-\tfrac49 W^2 F_R^2 .
 \label{eq:odd}
\end{equation}
This follows by expanding the gauge kinetic matrix and the potential in~\eqref{eq:th-couplings} about the RN background. We take $n\geq1$ here. The homogeneous electric displacement is treated separately in appendix~\ref{app:thermoresponse}.

With the time dependence $e^{-iwt}$ factored out as in section~\ref{sec:baryon}, the gauge-invariant vector amplitudes are $b_t=B_t+iwB_L$ and $b_\rho=B_\rho-B_L'$. Let $e=\cA_t'=6Q/\rho^3$. The Maxwell equation expresses both components through one displacement,
\begin{align}
 D&=\rho^3(b_t'+iw b_\rho+4e U_0/3),&
 b_t&=\frac{F}{k^2\rho}D',&
 b_\rho&=-\frac{iw}{k^2\rho F}D .
\end{align}
Substitution of $U_1=D/(2k\rho^2)$ then gives \eqref{eq:betti}, without division by $w$. In the electric convention of the STU model the background electric field of one charge has magnitude $\sqrt{2}|e|/3$. Its square produces the shift $8Q^2/\rho^6$, and the product of the two off-diagonal coefficients gives $(4kQ/\rho^4)^2$. This checks both the electric shift and the mixing in the STU identification.

To integrate the radial equations, we set $z=h^2/\rho^2$, $C=h^{-2}$, $b=Q^2/h^6$, $m=1+C+b$, and factor $(U_1,U_0)^{\mathsf T}=z\boldsymbol S(z)$. The radial problem becomes
\begin{align}
 0&=(p\boldsymbol S')'+\left[\frac{w^2 z}{4h^2 p}-\frac{k^2C}{4}
                   +\frac{z}{4}\,\mathbf V\right]\boldsymbol S,\nonumber\\
 p&=z(1-z)[1+(1+C)z-bz^2],\qquad
 \mathbf V=\begin{pmatrix}0&4kQ/h^4\\4kQ/h^4&-4m\end{pmatrix}.
 \label{eq:compact}
\end{align}
Primes in~\eqref{eq:compact} denote derivatives with respect to $z$, and scalar coefficients multiply the identity matrix. Both components of $\boldsymbol S$ are finite at $z=0$ when their logarithmic sources vanish. The ingoing solution behaves as $(1-z)^{-iw/(4\pi T L_3)}$ near the horizon $z=1$. Since $\mathbf V$ is constant it has a $\rho$-independent eigenbasis, with eigenvalues $d_\pm=-2m\pm2\sqrt{m^2+4k^2Cb}$. For $Q=0$ the plus eigenvector is pure electric displacement. Since $d_-<0$, the static quadratic form is positive in the minus channel. For a radial profile $s_+(z)$ in the plus channel it is
\begin{equation}
 \mathcal I[s_+]=
 \int_0^1 \left(p|s_+'|^2+\tfrac14(k^2C-zd_+)|s_+|^2\right)\dd z .
 \label{eq:betti-form}
\end{equation}
We first consider a mode with $\im w>0$ at $T>0$. The ingoing solution vanishes at the horizon and has finite norm. Integrating~\eqref{eq:compact} by parts gives
\[
 \mathcal I[s_+]=w^2\int_0^1\frac{z}{4h^2p}|s_+|^2\,\dd z .
\]
The surface term $p s_+^*s_+'$ vanishes at both ends. Thus $w^2$ is real, and a growing mode requires $w^2<0$. For $w=0$ we integrate the static equation directly. Horizon regularity again removes the surface term and gives $\mathcal I[s_+]=0$, without any assumption of finite norm. The positivity of the minus-channel form thus excludes both growing and static modes in that channel. A real nonzero $w$ is also excluded in either channel. The conserved radial flux $p\,\im(s_\pm^*s_\pm')$ vanishes at the source-free boundary and is nonzero for a nontrivial ingoing solution at the horizon.

A sufficient condition for positivity of~\eqref{eq:betti-form} in a given harmonic is $d_+\leq k^2C$, or $12Q^2\leq(4+k^2+4h^2)h^4$. This test is useful at large $n$ and covers $Q=0$. To obtain a uniform bound for all $n\geq1$ we retain the radial gradient term. For $b>0$ we define
\[
 \alpha=\frac{d_+}{4},\qquad \eta=1+C-b,\qquad
 G(z)=1+\eta z+bz(1-z) .
\]
Then $p=z(1-z)G$ and $\alpha(\alpha+m)=k^2Cb$. The combination $\eta$ controls the sign of the inverse susceptibility, since $4cL_3h^2K_B=\eta/m$ by~\eqref{eq:th-kb}. Also, $1+\eta=2\pi T L_3/h>0$, so $G$ is positive throughout $0\leq z\leq1$. Completing the square gives
\begin{equation}
 \mathcal I[s_+]=\int_0^1\!\dd z\,\left\{
 p\left|s_+'-\frac{\alpha}{2G}s_+\right|^2
 +\frac{\alpha}{4b}\left[\eta+\alpha\frac{1+\eta z}{G}\right]|s_+|^2
 \right\}.
 \label{eq:betti-square}
\end{equation}
Indeed, the two integrands in~\eqref{eq:betti-square} and~\eqref{eq:betti-form} differ by $-(\alpha/2)\,\partial_z[z(1-z)|s_+|^2]$, which integrates to zero for either set of boundary conditions.

For $n\geq1$ we have $\alpha>0$. If $\eta\geq0$, the coefficient of $|s_+|^2$ in~\eqref{eq:betti-square} is strictly positive, including at $\eta=0$. This proves~\eqref{eq:bound}. Moreover, at $\eta=0$ the expression in square brackets is bounded below by $\alpha_{n=1}/(1+b/4)>0$. Since $1+\eta z>0$ and $\alpha$ increases with $n$, the dipole minimizes this expression at every $z$. At fixed nonzero $Q$, continuity on the compact interval $0\leq z\leq1$ then guarantees positivity for all $n\geq1$ over an interval of radii just below the zero of $K_B$.

We located the marginal solutions by matching the regular horizon and source-free boundary solutions. For the growth rates an independent collocation calculation imposed the same boundary conditions in ingoing coordinates.

The same form tests whether dipole growth can occur closer to extremality than the last radius in a frequency scan. We consider $|q|=0.030$, for which the dipole remained damped down to the smallest radius tested. At extremality we set $a=h_e^2$, so that $C=1/a$, $b=2+C$ and $p/C=z(1-z)^2[a+(1+2a)z]$. We take the trial function
\[
 s_+(z)=\sqrt{a+(1+2a)z}\,(1-z)^{-19/40}.
\]
Substitution in~\eqref{eq:betti-form} at $k^2=3$ gives $\mathcal I[s_+]/C\simeq-0.0013003$. To obtain a trial function of finite norm, we cut it off smoothly over $1-z<\delta$. The change in the form is $O(\delta^{1/20})$, so its value remains negative for sufficiently small $\delta$. At fixed cutoff the form is continuous as $h$ approaches $h_e$ along the nonextremal branch. The variational bound therefore gives a negative eigenvalue $w^2$ and a growing dipole for sufficiently small positive $T$. This argument establishes growth below the scan without assigning a numerical radius to the onset.

\section{Ten-dimensional localization equations}\label{app:ten}

Using the $SO(4)$-invariant metric and five-form in~\eqref{eq:locfields}, we can write all the fluctuation equations in terms of the seven-dimensional metric $g_{ab}$, the radius $\mathfrak a$ of the $S^3$ and the two-form $K$. Substitution in the type IIB equations~\eqref{eq:locIIB} gives
\begin{align}
 R_{ab}[g]-3\mathfrak a^{-1}\nabla_a\nabla_b\mathfrak a
  &=\mathfrak a^{-6}(8K_{ac}K_b{}^c-2g_{ab}K^2),\nonumber\\
 2-\mathfrak a\Box\mathfrak a-2(\nabla\mathfrak a)^2
  &=2\mathfrak a^{-4}K^2,\qquad
 \nabla_a(\mathfrak a^{-3}K^{ab})=0,\qquad \dd K=0 ,
 \label{eq:seven}
\end{align}
where $K^2=K_{ab}K^{ab}$ and the covariant operations use $g$. The constant on the left of the $S^3$ component of the Einstein equation is the Ricci curvature of the unit $S^3$. Linearizing~\eqref{eq:seven} about~\eqref{eq:locuplift} includes both terms of the five-form variation~\eqref{eq:locdflux}.

\subsection{Neutral harmonics}\label{app:neutral}

We use the polar angle $\theta_1$ as the internal orbit coordinate and write $s_1=\sin\theta_1$. A metric preserving the symmetries of section~\ref{sec:neutral} can be written as
\begin{align}
 p&=\dd\theta_1+s_1(p_t\dd t+p_\rho\dd\rho),\qquad
 b=\dd\phi_1+b_t\dd t+b_\rho\dd\rho+s_1 b_\theta\dd\theta_1,\nonumber\\
 a&=\eta+a_t\dd t+a_\rho\dd\rho+s_1 a_\theta\dd\theta_1+s_1^2 a_\phi\dd\phi_1,\nonumber\\
 \dd s_{10}^2&=-c_1^2\dd t^2+2g_{t\rho}\dd t\dd\rho+c_2^2\dd\rho^2+c_3^2\dd\Omega_3^2
 +\tfrac16 c_4^2(p^2+s_1^2e^{2s_1^2\sigma}b^2)
 +\tfrac16 c_5^2\dd\Omega_{2,2}^2+\tfrac19 c_6^2 a^2 .
 \label{eq:neutralans}
\end{align}
Here $\dd\Omega_{2,2}^2$ is the metric on the second unit $S^2$. On the RN background the lapse is $c_1=\sqrt F$, the radial scale is $c_2=1/\sqrt F$, and the radius of the $S^3$ is $c_3=\rho$. Furthermore, $c_{4,5,6}=1$ and $a_t=\Phi$. The remaining shifts and $\sigma$ vanish. We fix the radial and polar coordinates by setting $\delta c_3=\delta a_\phi=0$, and fix the radial shifts $\delta g_{t\rho}=\delta b_\rho=\delta a_\rho=0$. In this gauge the horizon location varies as $\rho_H=h[1+\epsilon P_\ell(\cos\theta_1)]$ when its displacement is used to normalize the zero mode.

For $Y=P_\ell(\cos\theta_1)$ the two-form perturbation in~\eqref{eq:locmodeexp} is
\begin{align}
 e^{iwt}\,\delta K={}&Y\left(\tfrac12 K_{AB}e^A\wedge e^B+K_1v_1+K_2v_2\right)
   +e^A\wedge\big(J_A\dd Y+\widetilde J_A\star_1\dd Y\big).
 \label{eq:locneutralflux}
\end{align}
Here $\star_1$ is the Hodge dual for $\gamma_1$. Before imposing $\dd\delta K=0$ there are eleven radial amplitudes, three in $K_{AB}$, two multiplying the sphere volume forms, and three for each of the two vector harmonics. For the metric, the horizontal symmetric tensors in~\eqref{eq:locmodeexp} are $Y\gamma_1$, $Y\gamma_2$ and the traceless symmetrized derivatives of $\dd Y$ and $\star_1\dd Y$ on the first sphere. For $\ell=1$ both traceless tensors vanish. After imposing the constraints and regularity conditions, the static dipole problem has nine independent solutions at the horizon and nine source-free solutions at the AdS boundary.

The spin-two dimension is $\Delta_T=2+\sqrt{4+6\ell(\ell+1)}$. We write the perturbation of $c_1$ as $\delta c_1/\sqrt F=e^{-iwt}H_1(\rho)P_\ell(\cos\theta_1)$. Near the boundary, with $x=1/\rho$, $H_1$ contains the source term $J_T x^{4-\Delta_T}$ and the independent response term $V_T x^{\Delta_T}$, in addition to terms fixed locally by the sources. For the dipole, $\ell=1$, we have $\Delta_T=6$, and a second scalar saturates the Breitenlohner--Freedman bound. Its $x^2\log x$ coefficient is set to zero. All other independent sources also vanish. Varying $h$ with $J_T$ fixed gives a pole of $V_T/J_T$. Imposing $J_T=0$ and matching the two endpoint bases gives the same marginal solution. The first-order constraints are retained in this matching. At nonzero frequency we impose the ingoing boundary condition at the horizon and solve for the complex frequency of the mode.

The higher neutral harmonics supply a check both on the angular projection and on the charged continuation. Their neutral radii in table~\ref{tab:higher} also follow by solving the universal equation of \cite{univ} at the indicated $\lambda=6\ell(\ell+1)$. Only the dipole in this table was continued to finite frequency at nonzero charge.
\begin{table}[tb]
\centering
\begin{tabular}{rrrr}
\toprule
$\ell$ & $\lambda=6\ell(\ell+1)$ & $h$ at $q=0$ & $\max |q|$ on marginal curve\\
\midrule
1 & 12 &0.32389&0.034790\\
2 & 36 &0.20219&0.013158\\
3 & 72 &0.14613&0.0068074\\
4 &120 &0.11423&0.0041419\\
\bottomrule
\end{tabular}
\caption{Static localization in the $(\ell,0,0)$ harmonics. The final column gives the maximum value of $|q|$ for each harmonic, at which the upper and lower marginal radii merge.}\label{tab:higher}
\end{table}

\subsection{Charged harmonics}\label{app:charged}

For a perturbation with $r_K=m>0$, we use ingoing coordinates defined by $\dd v=\dd t+\dd\rho/F$, $\dd\psi_{\rm in}=\dd\psi-\Phi\,\dd\rho/F$, aligned with the boundary coordinates at infinity. We denote by $\eta_{\rm in}$ the fibre one-form in \eqref{eq:t11} with $\psi$ replaced by $\psi_{\rm in}$, and we set $\sigma_f=\eta_{\rm in}+\Phi\dd v$. We write $e^A=(\dd v,\dd\rho,\sigma_f)$, with $A=v,\rho,p$. The horizontal metric is $G_2=\sum_i\dd\Omega_{2,i}^2/6$. The angular and time dependence is $\widetilde Y_m=e^{-iwv}Y_m=e^{-iwv}(Y_1)^m$. In the highest-weight harmonic $Y_1$ of eq.~\eqref{eq:yone}, the angles on each base sphere are $(\theta_i,\phi_i)$, and the ingoing fibre angle is $\psi_{\rm in}$. The angular derivative of $Y_1$ obeys
\begin{equation}
 \dd_{\T}Y_1=Y_1\left(\tfrac i2\eta_{\rm in}-\tfrac12\beta_1-\tfrac12\beta_2\right),
 \qquad \beta_i=\tan(\theta_i/2)(\dd\theta_i-i\sin\theta_i\,\dd\phi_i).
\end{equation}
We keep the combination even under interchange of the spheres. The one-forms $\beta_i$ give the same-sphere traceless metric tensor discussed in section~\ref{sec:two}.

In the angular gauge used for the charged harmonics the fields take the form
\begin{align}
 \delta g_{10}=\widetilde Y_m\big[&h_{AB}e^A\odot e^B+B_g G_2
    +2\rho^2 S_g\dd\Omega_3^2
    +U_g(\beta_1\otimes\beta_1+\beta_2\otimes\beta_2)\big],\nonumber\\
 \delta K=\dd\big[&\widetilde Y_m(\rho^4 A_v\dd v+\rho^2 A_r\dd\rho+\rho^3 A_p\sigma_f)\big] .
 \label{eq:chargedans}
\end{align}
All coefficients depend only on $\rho$, with $U_g=0$ for $m=1$. Using Cartan's identity, $\mathcal L_X=\dd\,\iota_X+\iota_X\dd$, together with $\dd\delta K=0$ and $\mathcal L_{\partial_\psi}\delta K=im\,\delta K/2$, we obtain $\delta K=(2/im)\,\dd(\iota_{\partial_\psi}\delta K)$ for $m\ne0$. Writing $\delta K=\dd\Lambda$, we use the freedom to shift the one-form potential $\Lambda\to\Lambda+\dd\chi$, for a scalar $\chi$, to set its component along $\beta_1+\beta_2$ to zero. An even horizontal diffeomorphism removes the cross-sphere metric component, and three further diffeomorphisms remove $e^A\odot(\beta_1+\beta_2)$. The corresponding angular Einstein equations remain constraints. For example, we define $H_{vr}=h_{v\rho}$, $H_{rr}=\rho^2 h_{\rho\rho}$ and $H_{pp}=h_{pp}$. The cross-sphere constraint is
\begin{equation}
 2H_{vr}+F H_{rr}/\rho^2+9H_{pp}+2B_g+6S_g+24U_g=0 ,
 \qquad (U_g=0\ \text{for }m=1).
\end{equation}
Projecting \eqref{eq:seven} gives sixteen equations for eleven radial fields at $m=1$, and seventeen for twelve at $m=2$.

Let $x=1/\rho$. In these ingoing coordinates the radial amplitudes have regular Taylor expansions at a nonextremal horizon, including at synchronization, i.e., when $w_\chi=w-\tfrac{m}{2}\Omega_H=0$. There are six independent regular horizon amplitudes for $m=1$, and seven for $m=2$. For fields rescaled to have dimensionless frame components, the corresponding normalizable indices are
\begin{align}
 m=1:\ &\tfrac32,\ \tfrac92,\ \tfrac{11}2,\ \tfrac{15}2,\ \tfrac{17}2,\ \tfrac{19}2,
 \nonumber\\
 m=2:\ &3,\ 6,\ 7,\ 7,\ 9,\ 10,\ 11 .
\end{align}
For each normalizable index $d$, the corresponding source index is $4-d$. In the lowest charged sector, supersymmetry requires the alternative quantization, $\Delta=3/2$, for the scalar of mass $m_{\rm bulk}^2L^2=-15/4$~\cite{KWalt}. Its $x^{5/2}$ source must vanish while its $x^{3/2}$ response is free. This distinction survives a change to ingoing coordinates. For instance, with the other sources set to zero the two coefficients can be read from the internal metric trace
\[
 \exp\!\left[-i\int_\infty^\rho\frac{w+\Phi(\rho')/2}{F(\rho')}\,\dd\rho'\right]
       (9H_{pp}+4B_g)=a_L x^{3/2}+j_L x^{5/2}+\cdots ,
\]
where $a_L,j_L$ fix the normalizations of the response and source. For $m=2$ the light scalar has $\Delta=3$ and its $x$ term must vanish. Two independent sources occur at $x^{-3}$, one for spin two and one for the traceless tensor. They are fixed separately.

For the spin-two branches of sections~\ref{sec:one} and~\ref{sec:two} we impose synchronization. Following~\cite{ABK}, we match regular horizon solutions to source-free boundary solutions at an interior radius. We determine the marginal background by requiring the matching matrix to be singular. Its null vector fixes the perturbation up to normalization. We also fixed a unit spin-two source, with every other source set to zero, and checked for a pole at the resulting radius. For the dynamical continuation we set all sources to zero, impose regularity of the ingoing fields and allow both parts of $w$ to vary. Repeating the calculation on a finer radial grid, we find the same two crossings at each charge tested. The mode grows between the two marginal radii and is damped on either side. At each crossing the independently computed frequency satisfies the synchronization condition~\eqref{eq:synch}.

\subsection{Decoupling of the two chiral scalars}\label{app:scalar}

We extract the light scalar from each of the two charged systems of appendix~\ref{app:charged}. There are two steps. First we give a solution of all the metric and five-form equations in terms of a single radial field. We then give the inverse projection onto this field for a general coupled perturbation.

We set $m=r_K=1,2$ and $d=3m/2$. With the ingoing angles and time of~\eqref{eq:chargedans}, we denote the radial amplitude by $X$. Its relation to the wave function $Z$ in sections~\ref{sec:delta15} and~\ref{sec:delta3} is
\begin{equation}
 \Omega(\rho)=w+\tfrac m2\Phi(\rho)=w-\frac{d q}{\rho^2},\qquad
 Z(\rho)=\exp\!\left[-i\int_\infty^\rho
             \frac{\Omega(s)}{F(s)}\,\dd s\right] X(\rho) .
 \label{eq:scalar-phase}
\end{equation}
In particular $\Omega(h)=w_\chi$. We define
\begin{align}
 \mathfrak{D}&\equiv-\rho\partial_\rho,\qquad g=\frac{F}{\rho^2},\qquad
 C=\frac{q}{\rho^3},\qquad W=\frac{i\Omega}{\rho},\nonumber\\
 R&=2-g+\rho^{-2}-C^2,\qquad P=g\mathfrak{D}X+WX,\qquad
 \alpha=\frac{2}{d(d+1)},\qquad \beta=\frac{d-1}{d+1}.
 \label{eq:scalar-vars}
\end{align}
Here $g$ denotes the rescaled blackening function. In this notation the ingoing scalar equation is
\begin{equation}
 \mathcal K_d X\equiv
 g\mathfrak{D}^2X+\left(-4-\frac{2}{\rho^2}+2C^2+2W\right)\mathfrak{D}X
 +\left[d(4-d)-3W-2idC\right]X=0 .
 \label{eq:scalar-K}
\end{equation}
Expressing $X$ in terms of $Z$ using~\eqref{eq:scalar-phase}, we recover~\eqref{eq:light} or~\eqref{eq:three}. Equivalently, up to normalization and boundary terms, the quadratic radial action for the decoupled scalar at real frequency is
\begin{equation}
 I_d^{(2)}=\int_h^\infty\dd\rho\,\rho^3
 \left[-F|Z'|^2+\left(\frac{\Omega^2}{F}+d(4-d)\right)|Z|^2\right].
 \label{eq:scalar-action}
\end{equation}
For quasinormal modes we analytically continue the equation of motion in $w$.

In addition to $H_{vr},H_{rr},H_{pp}$ of appendix~\ref{app:charged}, we write
$H_{vv}=h_{vv}/\rho^2$, $H_{vp}=h_{vp}/\rho$ and $H_{rp}=\rho h_{\rho p}$. The complete perturbation set in~\eqref{eq:chargedans} is obtained from
\begin{equation}
\begin{aligned}
 H_{vv}&=\beta gX+\alpha(W^2X+RP),&
 H_{vr}&=-\beta X-\alpha\big[(R-W)\mathfrak{D}X+idCX\big],\\
 H_{rr}&=\alpha(\mathfrak{D}^2+\mathfrak{D})X,&
 H_{vp}&=-\tfrac{\alpha}{3}CP,\qquad
 H_{rp}=\tfrac{\alpha}{3}C \mathfrak{D}X,\\
 9H_{pp}&=B_g=X,&
 S_g&=-\tfrac12(\beta X+\alpha P),\qquad U_g=0,\\
 A_v&=\frac{P}{2d}-\frac{i\alpha}{4}CWX,&
 A_r&=-\frac{\mathfrak{D}X}{2d}-\frac{i\alpha}{4}C \mathfrak{D}X,\qquad
 A_p=-\frac{CX}{6(d+1)} .
\end{aligned}
\label{eq:scalar-lift}
\end{equation}
For instance, substituting~\eqref{eq:scalar-lift} into the cross-sphere Einstein equation gives the identity
\begin{equation}
 2H_{vr}+gH_{rr}+9H_{pp}+2B_g+6S_g+24U_g=\alpha\mathcal K_d X .
 \label{eq:scalar-constraint}
\end{equation}
To check the other components of~\eqref{eq:seven} we use $\mathfrak{D}g=4g-4-2/\rho^2+2C^2$, $\mathfrak{D}C=3C$ and $\mathfrak{D}W=W-2idC$. Each of the sixteen equations for $m=1$ and seventeen for $m=2$ reduces to a linear combination of $\mathcal K_d X$ and $\mathfrak{D}(\mathcal K_d X)$. This check includes the equation for the traceless perturbation at $m=2$.

Conversely, for arbitrary radial fields in~\eqref{eq:chargedans} we define
\begin{align}
 \mathcal T&=-2H_{vr}-gH_{rr}+9H_{pp}-6S_g
        +2(\mathfrak{D}-4)A_v-2W A_r-12C A_p,\nonumber\\
 \Pi_1&=\frac{\mathcal T+11B_g/2}{7},\qquad
 \Pi_2=\frac{\mathcal T+7B_g+18U_g}{10}.
 \label{eq:scalar-projection}
\end{align}
The linearization of~\eqref{eq:seven} and its radial derivatives imply $\mathcal K_d\Pi_m=0$ in the corresponding sector. We can check the normalization without imposing any equations. Evaluating~\eqref{eq:scalar-projection} on~\eqref{eq:scalar-lift} gives
\begin{equation}
 \Pi_m=X+\zeta_m\mathcal K_d X,\qquad
 \zeta_1=\frac{2}{105},\qquad \zeta_2=\frac{1}{60}.
 \label{eq:scalar-inverse}
\end{equation}
Thus for any solution we can subtract~\eqref{eq:scalar-lift} with $X=\Pi_m$. The remainder solves the coupled equations and has zero scalar projection. Neither map requires division by $w_\chi$, so the decomposition holds also at onset.

At a nonextremal horizon the Taylor expansion of the ingoing solution starts with
\begin{equation}
 X(h)=X_h,\qquad
 \big[F'(h)-2iw_\chi\big]X'(h)
 =-\left[d(4-d)-\frac{3iw_\chi}{h}-\frac{2idq}{h^3}\right]X_h .
 \label{eq:scalar-ir}
\end{equation}
At synchronization $g(h)=W(h)=P(h)=0$, hence $H_{vv}(h)=H_{vp}(h)=0$. The surface $\rho=h$ remains null with generator $\chi$ to linear order. There is no coordinate displacement of the horizon in this gauge. The fractional perturbation of the proper radius of its $S^3$ is therefore $\epsilon\re[\widetilde Y_m S_g(h)]$, with $\widetilde Y_m=e^{-iwv}Y_m$ as in appendix~\ref{app:charged}. Since $S_g(h)=-\beta X_h/2$, we obtain the factors $-1/10$ in~\eqref{eq:light-radius} and $-1/4$ in~\eqref{eq:three-radius}.

Finally, $9H_{pp}+4B_g=5X$ on the scalar solution. Thus for $m=1$ the coefficients of the phase-corrected trace in appendix~\ref{app:charged} are $a_L=5a$ and $j_L=5j$. In the ingoing variables,
\[
 X=a x^{3/2}+(j-iwa)x^{5/2}+O(x^{7/2}),\qquad x=1/\rho .
\]
The vanishing-source condition fixes the subleading coefficient to $-iwa$. For $m=2$ the source is the coefficient of $x$, and at zero source $X$ starts at order $x^3$.

\subsection{Tensor harmonics on the boundary \texorpdfstring{$S^3$}{three-sphere}}\label{app:s3tensor}

The spin-two localization modes of section~\ref{sec:loc} preserve the round metric on the horizon $S^3$ up to a change of its radius. Here we consider a traceless deformation of this metric. Since it breaks $SO(4)$, we return to the ten-dimensional equations~\eqref{eq:locIIB}. Here $\widehat D$ is the covariant derivative on the unit $S^3$ and $\mathbb T_{ij}$ is a tensor harmonic~\cite{KIneutral,KIcharged},
\begin{equation}
 \widehat D^i\mathbb T_{ij}=0,\qquad \mathbb T^i{}_i=0,\qquad
 -\widehat D^2\mathbb T_{ij}=[n(n+2)-2]\mathbb T_{ij},\qquad n\geq2 .
 \label{eq:s3tt-harm}
\end{equation}
The only nonzero metric perturbation is
\[
 \delta g_{ij}=2\rho^2 H(x^a)\mathbb T_{ij},\qquad
 H=e^{-iwt}Z(\rho)Y ,
\]
where $Y$ is any scalar harmonic on $\T$ in~\eqref{eq:lambda}.

Each term in the background five-form~\eqref{eq:locuplift} has either three legs or no legs on $S^3$. Its Hodge dual therefore depends on the sphere metric only through the volume element, whose first variation vanishes by tracelessness. Thus $\delta F_5=0$ satisfies both self-duality and the Bianchi identity. The five-form contribution to the mixed component $R^i{}_j$ is proportional to $\delta^i{}_j$ and its coefficient is unchanged for the same reason. The remaining Einstein equations are satisfied by transversality and tracelessness.

Let $\nabla_a$ refer to the seven-dimensional background metric in~\eqref{eq:locfields}. Varying the mixed connections gives $\delta\Gamma^i{}_{aj}=(\partial_a H)\mathbb T^i{}_j$ and $\delta\Gamma^a{}_{ij}=-\nabla^a(\rho^2 H)\mathbb T_{ij}$. Including the intrinsic curvature of the unit sphere gives
\begin{equation}
 \delta R^i{}_j=-\frac{1}{\rho^3}\nabla_a(\rho^3\nabla^a H)\mathbb T^i{}_j
 +\frac{H}{\rho^2}(-\widehat D^2+2)\mathbb T^i{}_j=0 .
 \label{eq:s3tt-einstein}
\end{equation}
The curvature term cancels the $-2$ in~\eqref{eq:s3tt-harm}. In the wave operator the time derivative enters through $\partial_t-\Phi\partial_\psi$, so the frequency combination is $w+r_K\Phi/2=w_\chi-r_K\cA_t/2$ by~\eqref{eq:synch}. We obtain
\begin{equation}
 \frac{1}{\rho^3}(\rho^3 F Z')'
 +\left[\frac{(w_\chi-r_K\cA_t/2)^2}{F}
 -\lambda-\frac{n(n+2)}{\rho^2}\right] Z=0 .
 \label{eq:s3tt-radial}
\end{equation}

At synchronization the potential in the radial quadratic form is
\[
 V_T=\frac{n(n+2)}{\rho^2}+\lambda-\frac{r_K^2\cA_t^2}{4F}.
\]
For the two families of internal harmonics considered in section~\ref{sec:loc}, eq.~\eqref{eq:lambda} gives
\[
 \lambda=\begin{cases}
  6\ell(\ell+1), & (j_1,j_2,|r_K|)=(\ell,0,0),\\
  \tfrac{3\ell}{2}\big(4+\tfrac{3\ell}{2}\big),
    & (j_1,j_2,|r_K|)=(\tfrac{\ell}{2},\tfrac{\ell}{2},\ell).
 \end{cases}
\]
Since $j_i\geq |r_K|/2$, the second family minimizes $\lambda$ at fixed $|r_K|$.
Moreover, the horizon generator is timelike everywhere outside the horizon. Indeed, for $u_Q=Q^2/h^4\leq1+2h^2$ by~\eqref{eq:thermo},
\begin{equation}
 -\bar g_{10}(\chi,\chi)=F-\frac{\cA_t^2}{9}
 =\left(1-\frac{h^2}{\rho^2}\right)(1+h^2+\rho^2-u_Q)>0,\qquad \rho>h .
 \label{eq:s3tt-bound}
\end{equation}
It follows that $V_T\geq n(n+2)/\rho^2+6|r_K|>0$ for every internal harmonic.

For a source-free solution, $Z=O(\rho^{-2-\sqrt{4+\lambda}})$. At real frequency the conserved flux argument of appendix~\ref{app:chiral-checks} now requires $w_\chi=0$ at a nonextremal horizon. Integrating~\eqref{eq:s3tt-radial} then gives
\[
 \mathcal I_T[Z]\equiv\int_h^\infty\!\dd\rho\,\rho^3
 \left(F|Z'|^2+V_T|Z|^2\right)=0 .
\]
For $\im w>0$ the derivation of~\eqref{eq:angular-growth} applies with $w\to w_\chi$ and $\cA_t\to-r_K\cA_t/2$, giving instead
\[
 \mathcal I_T[Z]=- |w_\chi|^2\int_h^\infty\!\dd\rho\,\frac{\rho^3}{F}|Z|^2<0 .
\]
Both results contradict strict positivity for any nonzero $Z$. This excludes marginal and growing tensor harmonics on $S^3$ for all Reeb charges. The argument leaves open the coupled scalar and vector sectors on $S^3$.

\section{Local thermodynamic stability of the RN black holes}\label{app:thermodynamics}

We study the local stability of the homogeneous RN branch under variations of the entropy and both conserved charges, at fixed boundary volume $V_3=2\pi^2L_3^3$. As in appendix B.2 of~\cite{STU}, the test is positivity of the Hessian of the total energy with respect to the extensive variables. Our independent variables are $(S,\mathcal Q_R,\mathcal Q_B)$, where $\mathcal Q_R$ is the conventional $R$-charge. The RN solution determines the restriction of the equation of state to $\mathcal Q_B=0$, but not its second derivative in the baryonic direction. To obtain that derivative we turn on an infinitesimal, homogeneous baryonic electric flux in the Betti-vector truncation introduced in section~\ref{sec:five}. Its action, given in (2.24) of~\cite{baryon}, is written in our conventions in~\eqref{eq:th-action}.

\subsection{Effective action and electric backgrounds}\label{app:thermoaction}

We use the CF Betti-vector truncation with five-form flux parameter $k=2$ and constant axion and dilaton~\cite{CF,baryon}. We denote the scalar fields by $\phi^i=(u,v,w_{\rm geom})$, and the vectors by $A^I=(A,J,B)$, where $J=a_1^J$ and $B=a_1^\Phi$. The graviphoton and the massive vector are $\cA=A-2J$ and $\mathcal V=A+J$. We set the Stueckelberg scalar $a=0$, so that $\dd a-2\mathcal V=-2(A+J)$. In this appendix contractions of two-forms are component contractions, without the factor $1/2$ of the form inner product. In AdS units the bulk action is
\begin{align}
 2\kappa_5^2 S_5={}&\int \dd^5x\sqrt{-g}\biggl[
 R-\frac12 G_{ij}\partial_\mu\phi^i\partial^\mu\phi^j-\mathcal P
 -\frac14 Z_{IJ}F^I_{\mu\nu}F^{J\mu\nu}
 -\frac12\mathsf M_{IJ}A^I_\mu A^{J\mu}\biggr]\nonumber\\
 &+\int A\wedge(\dd J\wedge\dd J-\dd B\wedge\dd B),
 \qquad F^I=\dd A^I .\label{eq:th-action}
\end{align}
With $w_g=w_{\rm geom}$, its couplings are
\begin{align}
 G&=\begin{pmatrix}56/3&8/3&0\\8/3&8/3&0\\0&0&8\end{pmatrix},\qquad
 \mathsf M_{IJ}=16e^{-8u}\ell_I\ell_J,\quad \ell_I=(1,1,0),\nonumber\\
 Z_{AA}&=e^{8(u+v)/3},\qquad Z_{AJ}=Z_{AB}=0,\nonumber\\
 Z_{JJ}=Z_{BB}&=2e^{-4(u+v)/3}\cosh(4w_g),\qquad
 Z_{JB}=Z_{BJ}=-2e^{-4(u+v)/3}\sinh(4w_g),\nonumber\\
 \mathcal P&=-24e^{-(14u+2v)/3}\cosh(2w_g)
      +4e^{(-20u+4v)/3}\cosh(4w_g)+8e^{-(32u+8v)/3} .
 \label{eq:th-couplings}
\end{align}
The common RR vector prefactor $\cosh(4w_g)$ follows from (7.6) of~\cite{CF} or from (7.7) of~\cite{HKPT} upon replacing their $\lambda$ by $2w_g$.

For a static homogeneous electric configuration we take
\begin{equation}
 L^{-2}\dd s_5^2=-N(\rho)^2 f(\rho)\,\dd t^2+\frac{\dd\rho^2}{f(\rho)}+\rho^2\dd\Omega_3^2,
 \qquad A^I=\mathsf a^I(\rho)\,\dd t,\qquad \phi^i=\phi^i(\rho),
 \label{eq:th-ansatz}
\end{equation}
where $t=t_{\rm phys}/L_3$. On the RN solution the two metric functions reduce to $N(\rho)=1$ and $f(\rho)=F(\rho)$, with $F$ given in~\eqref{eq:rn}. The Chern--Simons term makes no contribution. We define
\begin{equation}
 \mathcal K=\phi'{}^{T}G\phi',\qquad
 \mathcal X=\frac{\mathsf a'{}^{T}Z\mathsf a'}{N^2},\qquad
 \mathcal Y=\frac{\mathsf a^{T}\mathsf M\mathsf a}{fN^2},
\end{equation}
and let primes denote $\rho$ derivatives. Up to boundary terms, the radial action density after dropping the common angular and gravitational factor is $3N[2\rho(1-f)-\rho^2f']+N\rho^3[(\mathcal X+\mathcal Y-f\mathcal K)/2-\mathcal P]$. Varying the radial action with respect to both metric functions $f,N$, the electric potentials $\mathsf a^I$, and the scalars $\phi^i$ gives
\begin{align}
 f'&=\frac{2(1-f)}{\rho}-\frac{\rho}{6}(f\mathcal K+\mathcal X+\mathcal Y+2\mathcal P),
 \qquad \frac{N'}{N}=\frac{\rho}{6}\biggl(\mathcal K+\frac{\mathcal Y}{f}\biggr),\nonumber\\
 \biggl(\frac{\rho^3}{N}Z\mathsf a'\biggr)'&=\frac{\rho^3}{Nf}\mathsf M\mathsf a,\nonumber\\
 \bigl(N\rho^3 fG_{ij}\phi^{j\prime}\bigr)'&=N\rho^3\biggl[\mathcal P_{,i}
 -\frac{\mathsf a'{}^T Z_{,i}\mathsf a'}{2N^2}
 -\frac{\mathsf a^T\mathsf M_{,i}\mathsf a}{2fN^2}\biggr].
 \label{eq:th-radial}
\end{align}
The RN solution has $u=v=w_g=\mathcal V=B=0$, $N=1$, and $\mathsf a=(\cA_t,-\cA_t,0)^T/3$. The scalar and massive-vector equations are then satisfied. With $e=\cA_t'$ the remaining equations are $(\rho^3e)'=0$ and $\rho f'+2(f-1)-4\rho^2+\rho^2e^2/18=0$. The horizon condition $f(h)=0$ and the gauge choice $\cA_t(h)=0$ give the solution~\eqref{eq:rn} with mass and temperature~\eqref{eq:thermo}. Since $\mathsf M_{BI}=0$, the baryonic Maxwell equation implies that the radial electric flux $\rho^3 Z_{BI}\mathsf a^{I\prime}/N$ is conserved. This flux vanishes on the RN background, which carries only $R$-charge. To describe a perturbation that adds a small, homogeneous baryonic charge, we introduce the constant $D$ by
\begin{equation}
 D\equiv\frac12\,\delta\!\left(\frac{\rho^3}{N}\,Z_{BI}\mathsf a^{I\prime}\right).
 \label{eq:baryonic-displacement}
\end{equation}
In our normalization the corresponding change in the total baryonic charge is $\delta\mathcal Q_B=2cD$, where $c$ is the KW central charge.

\subsection{Homogeneous baryonic response}\label{app:thermoresponse}

Exchange of the two internal spheres reverses $(B,w_g)$ and leaves all other fields in \eqref{eq:th-ansatz} even. Thus only $B_t$ and $W=\delta w_g$ need to be varied to first order. The horizon radius $h$ and electric charge parameter $Q$ can be held fixed. The homogeneous electric part of the quadratic action~\eqref{eq:odd}, including the radial volume factor, is
\begin{equation}
 \rho^3\left[-4F(W')^2+16W^2+(B_t')^2+\frac83 eW B_t'+\frac89 e^2 W^2\right],
 \qquad e=\frac{6Q}{\rho^3} .\label{eq:th-odd-action}
\end{equation}
For the homogeneous perturbation, the conserved baryonic electric displacement $D$ defined in~\eqref{eq:baryonic-displacement} takes the form given in the first line below. We use this relation to eliminate $B_t'$ from the scalar equation in the second line.
\begin{align}
 D&=\rho^3\left(B_t'+\frac43 eW\right),\qquad D'=0,\nonumber\\
 0&=\frac{1}{\rho^3}\bigl(\rho^3 F W'\bigr)'
     +\left(4-\frac{8Q^2}{\rho^6}\right)W+\frac{2QD}{\rho^6} .\label{eq:th-odd}
\end{align}
The scalar saturates the AdS$_5$ Breitenlohner--Freedman bound. Its source is the coefficient of $\rho^{-2}\log\rho$, which we set to zero. At a nonextremal horizon we require that $W$ be regular and impose $B_t(h)=0$. To impose the two endpoint conditions, we set $z=h^2/\rho^2$, $y=1-z$, $U=\rho^2W$ and define
\begin{gather}
 C=h^{-2},\quad b=Q^2/h^6,\quad m=1+C+b,\nonumber\\
 g=2+C-b,\quad d=\frac{QD}{2h^4},\quad
 p=z(1-z)\bigl[1+(1+C)z-bz^2\bigr] .
\end{gather}
Then $(pU_{,z})_{,z}-mzU+dz=0$ and $B_{t,z}=-D/(2h^2)+4QzU/h^4$. The general UV scalar solution has $U=U_\infty+\mathcal J\log z-C\mathcal J z+O(z^2\log z)$, where $\mathcal J$ is the coefficient of the logarithmic scalar source. We set $\mathcal J=0$, so that $U_\infty$ and $U_h$ are the values of $U$ at the AdS boundary and at the horizon, respectively. In the gauge $B_t(h)=0$, the boundary value $B_\infty$ determines the baryonic chemical potential, $\mu_B=B_\infty/L_3$. The boundary and horizon expansions then read
\begin{align}
 U_{\rm UV}&=U_\infty+\frac{mU_\infty-d}{4}z^2+O(z^3),&
 B_{t,\rm UV}&=B_\infty-\frac{D}{2h^2}z+\frac{2QU_\infty}{h^4}z^2+O(z^3),\nonumber\\
 U_{\rm H}&=U_h+\frac{mU_h-d}{g}y+O(y^2),&
 B_{t,\rm H}&=\biggl(\frac{D}{2h^2}-\frac{4QU_h}{h^4}\biggr)y+O(y^2).
 \label{eq:th-endpoints}
\end{align}
These data specify the radial boundary-value problem at fixed $D$. In fact, it can be solved analytically. In the coordinate $\rho$ the scalar equation for $U$ takes the form
\begin{equation}
 \left(\frac{F}{\rho}U'\right)'-\frac{4M}{\rho^5}U=-\frac{2QD}{\rho^5} .
\end{equation}
At fixed $D$, the difference of two admissible solutions obeys the homogeneous equation. Multiplication by that difference and integration over the exterior gives the sum of two nonnegative integrals with weights $F/\rho$ and $4M/\rho^5$. The surface terms vanish with the stated boundary conditions, so the solution is unique. It is
\begin{equation}
 W=\frac{QD}{2M\rho^2},\qquad
 B_t=\frac{D}{2h^2}(1-z)-\frac{Q^2D}{Mh^4}(1-z^2) .\label{eq:th-response}
\end{equation}

\subsection{Energy Hessian at fixed volume}\label{app:thermohessian}

Differentiating the radial action density in~\eqref{eq:th-odd-action} with respect to $B_t'$ gives the baryonic electric flux $2D$. Integrating over the unit $S^3$ supplies a factor of $2\pi^2$, giving the overall normalization $c=\pi L^3/(8G_5)$. In the bulk $B=a_1^\Phi$ convention the resulting total charge is $\mathcal Q_B=2cD$, and the physical source is $\mu_B=B_\infty/L_3$.\footnote{For the conventional baryon charges $+1$ and $-1$ of the bifundamentals, the wrapped D3 dibaryon has charge $N$. Its charge in the $a_1^\Phi$ normalization is $3N/4$, from (6.10) of~\cite{HKPT} and $A^{\rm HKPT}=\sqrt{2}\,a_1^\Phi$ in~\cite{baryon}. Thus $(\mu_B^{\rm conv},\mathcal Q_B^{\rm conv})=(3\mu_B/4,4\mathcal Q_B/3)$, a rescaling that does not affect the sign of the corresponding Hessian entry.} Since $S=4\pi c h^3$ and $\mathcal Q_R=4cQ$ (see eq.~\eqref{eq:extensive}), holding $h,Q$ fixed is equivalent to holding $S,\mathcal Q_R$ fixed. With $u_Q=Q^2/h^4$, \eqref{eq:th-response} gives
\begin{equation}
 K_B\equiv\left.\frac{\partial\mu_B}{\partial\mathcal Q_B}\right|_{S,\mathcal Q_R,L_3}
 =\frac{1}{4cL_3h^2}\left(1-\frac{2Q^2}{Mh^2}\right)
 =\frac{1+h^2-u_Q}{4cL_3h^2(1+h^2+u_Q)} .\label{eq:th-kb}
\end{equation}

The first law at fixed $L_3$ reads $\dd E=T\dd S+(\mu/2)\dd\mathcal Q_R+\mu_B\dd\mathcal Q_B$, with $\mu L_3=3Q/h^2$. The $\mathcal Q_B=0$ energy is $(E-E_{\rm vac})L_3=3cM$. Exchange symmetry makes $E$ even in $\mathcal Q_B$ so that its mixed baryonic Hessian entries vanish. The Hessian on the RN branch is therefore the direct sum of the inverse baryonic susceptibility $K_B$ in~\eqref{eq:th-kb} and the $(S,\mathcal Q_R)$ block.
\begin{equation}
 H_{(S,R)}=\begin{pmatrix}
 \dfrac{2h^2-1+5u_Q}{24\pi^2 cL_3 h^4}&-\dfrac{Q}{4\pi cL_3h^5}\\[3pt]
 -\dfrac{Q}{4\pi cL_3h^5}&\dfrac{3}{8cL_3h^2}
 \end{pmatrix} .\label{eq:th-even}
\end{equation}
For $T>0$, positivity of the energy Hessian is equivalent to concavity of $S(E,\mathcal Q_R,\mathcal Q_B)$ at the same fixed volume (see also~\cite{GIKS}). The two Hessian forms are related by the first-law change of differentials and an overall factor $-1/T$. The charge diagonal entry of \eqref{eq:th-even} is positive, and the Schur complement has the sign of $2h^2+u_Q-1$. Thus the full fixed-volume Hessian is positive definite precisely when
\begin{equation}
 2h^2+u_Q>1,\qquad u_Q<1+h^2 .\label{eq:th-positive}
\end{equation}
The first inequality, $2h^2+u_Q>1$, ensures local thermodynamic stability under variations of the entropy and $R$-charge at fixed volume and zero baryonic charge. The second, $u_Q<1+h^2$, ensures stability under variations of the baryonic charge at fixed volume, entropy and $R$-charge.

At the onset of thermodynamic instability in the baryonic direction, $u_Q=1+h^2$ and $K_B=0$. Equivalently, $Q^2=h^4(1+h^2)$, so~\eqref{eq:thermo} gives $T L_3=h/(2\pi)$, which is positive for every $h>0$. The $(S,\mathcal Q_R)$ block of the energy Hessian is still positive definite, since $2h^2+u_Q-1=3h^2>0$. Thus the only marginal variation is a change in baryonic charge at fixed entropy, $R$-charge and volume. The $(S,\mathcal Q_R)$ block also remains positive definite in the extremal limit, $T\to0^+$, at fixed nonzero $R$-charge.

At fixed volume and fixed values of both charges, only the entropy varies. Local thermodynamic stability then requires $(\partial T/\partial S)_{\mathcal Q_R,\mathcal Q_B,L_3}>0$.

\subsection{Comparison with the equal-charge STU black hole}\label{app:thermostu}

The two STU charge-difference directions are related by permutation symmetry. It suffices to compute the response in one of them and compare it to~\eqref{eq:th-kb}.

In the conventions of appendix B.1 of~\cite{STU}, the three dimensionless STU charge parameters have the common value $\kappa_1=\kappa_2=\kappa_3=\kappa$ on the equal-charge solution. We introduce the auxiliary scale $T_0$ by $\pi T_0 L_3=h/\sqrt{1+\kappa}$, and write $K=L_3^{-2}$, $\sigma=(\pi T_0)^2$, and $\beta=K+\sigma(1+\kappa)^3$. The radial coordinate is related to $\rho$ by $\rho^2=L_3^2\sigma(1/r+\kappa)$, where $r=1$ at the horizon. Comparing the metric to~\eqref{eq:rn} gives
\begin{equation}
 h^2=L_3^2\sigma(1+\kappa),\qquad
 M=L_3^4\sigma(\beta+2K\kappa),\qquad
 Q^2=L_3^6\sigma^2\kappa(\beta+K\kappa) .
\end{equation}
We vary $\kappa_1=\kappa+\varepsilon$, $\kappa_2=\kappa-\varepsilon$, $\kappa_3=\kappa$ at fixed $T_0,K$. Neither the entropy, the sum of the charges, nor $\beta$ changes to first order. The STU chemical potentials and total charges are $\mu_i=Y_i/(1+\kappa_i)$ and $\mathcal Q_i=c_{\mathcal N=4}L_3^3\sigma Y_i$, where $c_{\mathcal N=4}$ is the central charge of the dual $\mathcal N=4$ supersymmetric Yang--Mills theory and $Y_i=\sqrt{2\kappa_i(\beta+K\kappa_i)}$. Differentiation in this direction gives
\begin{equation}
 \frac{\delta\mu_1}{\delta\mathcal Q_1}
 =\frac{1}{c_{\mathcal N=4}L_3h^2}
   \left(1-\frac{2\kappa(\beta+K\kappa)}{(\beta+2K\kappa)(1+\kappa)}\right)
 =\frac{1}{c_{\mathcal N=4}L_3h^2}\left(1-\frac{2Q^2}{Mh^2}\right) .
 \label{eq:th-stu-response}
\end{equation}
The action normalization of~\cite{STU} is matched at quadratic order by $A^{1,2}_{\rm STU}=\sqrt{2}\,\cA/3\pm\sqrt{2}\,B$, $A^3_{\rm STU}=\sqrt{2}\,\cA/3$, and $(\phi_1,\phi_2)_{\rm STU}=(0,2\sqrt{2}W)$. Thus $\mu_B=(\mu_1-\mu_2)/(2\sqrt{2})$ and the corresponding charge is $\sqrt{2}(\mathcal Q_1-\mathcal Q_2)$ before replacing the overall gravitational normalization. With $c_{\mathcal N=4}$ replaced by $c$, the resulting inverse susceptibility is one fourth of \eqref{eq:th-stu-response}, in agreement with \eqref{eq:th-kb}.

To relate this result to the thermodynamic criterion in fig.~2 of~\cite{STU}, we consider the charge block $H_{ij}=(\partial\mu_i/\partial\mathcal Q_j)_{S,V_3,\mathcal Q_{k\ne j}}$ of the STU energy Hessian. Choosing $Q\geq0$ on the equal-charge branch, we have $\mu_i=\sqrt{2}Q/(L_3h^2)$ and $\mathcal Q_i=\sqrt{2}c_{\mathcal N=4}Q$. Thus at fixed $S,V_3$ the common charge variation has eigenvalue $1/(c_{\mathcal N=4}L_3h^2)$. The other two eigenvalues are given by~\eqref{eq:th-stu-response}. Defining $\mathcal R=1-2Q^2/(Mh^2)$, we obtain
\begin{equation}
 c_{\mathcal N=4}L_3h^2 H_{ij}=\mathcal R\,\delta_{ij}+\frac{1-\mathcal R}{3},
 \qquad
 \Delta_2=\frac{\mathcal R(2+\mathcal R)}{3(c_{\mathcal N=4}L_3h^2)^2} .
 \label{eq:stu-minor}
\end{equation}
Here $\Delta_2$ is the leading two-charge principal minor of~\cite{STU}. Since $-1<\mathcal R\leq1$, it has the sign of $\mathcal R=\eta/m$, and hence of $K_B$.

In terms of $x=K/\sigma$, the parameters of appendix~\ref{app:betti-checks} are $C=x/(1+\kappa)$ and $b=\kappa[1+x/(1+\kappa)^2]$. It follows that
\begin{equation}
 \eta=1-\kappa+\frac{x}{(1+\kappa)^2},\qquad
 \left.\frac{K}{(\pi T_0)^2}\right|_{\Delta_2=0}
 =(\kappa-1)(1+\kappa)^2 .
 \label{eq:stu-threshold}
\end{equation}
The expansion of $(1+\kappa)^2\mathcal R(2+\mathcal R)$ in $x$ reproduces (B.19) of~\cite{STU}. The cubic polynomial in $\kappa-1$ in eq.~(B.20) of~\cite{STU} is therefore exact. By~\eqref{eq:betti-square}, every clumping threshold at positive curvature satisfies $K_{\rm crit}^{(n)}/(\pi T_0)^2<(\kappa-1)(1+\kappa)^2$. In particular, the black dipole curve in the right panel of fig.~2 of~\cite{STU} lies strictly below the red $\Delta_2=0$ curve for $\kappa>1$ wherever the dipole threshold exists.

The volume variation considered in appendix B.2 of~\cite{STU} probes a separate mechanical direction, absent when $L_3$ is part of the fixed boundary geometry. For comparison, we use the vacuum-subtracted energy $E_{\rm sub}=E-E_{\rm vac}$ of~\eqref{eq:extensive}, as in the STU equation of state. Under the formal variation $(S,\mathcal Q_R,V_3)\mapsto\lambda(S,\mathcal Q_R,V_3)$ at $\mathcal Q_B=0$, the parameters $(h,Q,L_3)$ become $(\lambda^{1/3}h,\lambda Q,\lambda^{1/3}L_3)$. Hence
\begin{equation}
 E_{\rm sub}(\lambda)=\frac{3c}{L_3}\left[h^2\lambda^{1/3}+
       \left(h^4+\frac{Q^2}{h^2}\right)\lambda\right],\qquad
 E_{\rm sub}''(1)=-\frac{2c h^2}{3L_3}<0 .
\end{equation}
The curvature term in the RN mass thus supplies a negative direction for this extended, vacuum-subtracted Hessian even when \eqref{eq:th-positive} holds. A test with the unsubtracted energy would also have to include the volume dependence of the vacuum energy.

\section{Consistency checks on the numerics}\label{app:numchecks}

At zero charge the spin-two thresholds agree with the universal equation of~\cite{univ}. For $\lambda=12$ and $21$ we recover the radii $h\simeq0.32389$ and $0.25704$ of the $\ell=2$ and $3$ harmonics on $S^5$~\cite{BL}. In the black-brane limit we reproduce $T_{\rm sc}/|\mu|\simeq0.030338$~\cite{flux} and the higher onset temperature of the $\Delta=3/2$ scalar anticipated in~\cite{GHPT}. At finite curvature the baryonic modes of fig.~\ref{fig:baryonic} (left panel) reproduce the growth and damping rates of the first three charge-difference harmonics of~\cite{STU}.

We checked the poles of the static or synchronized response against the zeroes of $\im w$ and repeated the matching at higher radial resolution. For the charged spin-two modes this tests both marginal radii. For the light scalar we compared shooting with an independent spectral calculation in ingoing coordinates. We also solved the coupled ten-dimensional equations without using the reduction of appendix~\ref{app:scalar}. At $|q|=0.030$ and $h=0.17312$, the decoupled scalar equation and the coupled ten-dimensional system both give $\im w>0$ between the two scalar thresholds (see fig.~\ref{fig:scalarloc}). At $|q|=1$ the coupled $\Delta=3$ system reproduces the singlet onset and the sign of $\im w$ on either side.

On all the spin-two marginal curves we studied, including the higher neutral harmonics of table~\ref{tab:higher}, we find $2h^2+u_Q<1$, where $u_Q=q^2/h^4$. By~\eqref{eq:th-positive} the energy Hessian still has a negative eigenvalue when the last spin-two mode returns to damping. At the light scalar onset we find
\begin{equation}
 1<u_Q<1+h^2\,,\qquad h=h_{3/2}\,.
 \label{eq:light-order}
\end{equation}
Since $u_Q$ increases as $h$ decreases at fixed charge, even the lower spin-two crossings precede the light scalar onset. The Hessian is positive definite at $h_{3/2}$. We also find $h_{3/2}>h_{\rm sc}$ throughout the range of comparison. We prove both this ordering and~\eqref{eq:light-order} in appendix~\ref{app:scalar-order}. Close to extremality the baryonic dipole can grow beyond the reach of the frequency scan, as shown analytically at $|q|=0.030$ in appendix~\ref{app:betti-checks}.

\section[Ordering of thresholds and persistence of scalar instabilities]{Ordering of the instability thresholds\\and persistence of scalar instabilities}\label{app:scalar-order}

In this section we prove that as the mass decreases at fixed nonzero $R$-charge, the $\Delta=3/2$ scalar reaches its first marginal radius while the inverse baryonic susceptibility is still positive and the dimension-three modes are still stable. We compare the marginal solutions of~\eqref{eq:light} and~\eqref{eq:three}. The relation~\eqref{eq:three-shift} then gives the comparison with both singlets. We also establish analytically the direction of the crossings observed numerically in sections~\ref{sec:sc} and~\ref{sec:delta15}.

At synchronization, $w=dq/h^2$ for either $d=3/2$ or $d=3$. With $z=h^2/\rho^2$ and $u_Q=q^2/h^4$, we write $F=(1-z)G$, where $G=1+h^2+\rho^2-u_Qz$. The two radial equations take the common form
\begin{equation}
 (\rho^3 FZ')'+\rho^3\left[d(4-d)+\frac{d^2u_Q(1-z)^2}{F}\right]Z=0 .
 \label{eq:ord-scalar}
\end{equation}
We take $Z$ real and regular at the nonextremal horizon. We define
\begin{equation}
 P=\rho(1-z^2),\qquad
 \mathcal B=1-\frac{P^2+u_Q(1-z)^2}{F}
            =\frac{1-u_Q+h^2z(1+z)}{G}.
 \label{eq:ord-B}
\end{equation}
Since $(\rho^3 P)'=4\rho^3$, the quadratic form for~\eqref{eq:ord-scalar} can be written as
\begin{equation}
 \mathcal I_d[Z]=\int_h^\infty\!\dd\rho\,\rho^3
 \left[F\left(Z'+\frac{dP}{F}Z\right)^2+d^2\mathcal B Z^2\right].
 \label{eq:ord-form}
\end{equation}
Expanding the square adds the total derivative $d(\rho^3 P Z^2)'$ to the bulk integrand. For $d=3$ the surface term vanishes for $Z=O(\rho^{-3})$. For $d=3/2$ it implements the KW boundary condition. Indeed, using~\eqref{eq:light-uv}, the boundary variation at infinity is
\begin{equation}
 2\lim_{\rho\to\infty}\rho^3(FZ'+dPZ)\,\delta Z=-2j\,\delta a .
\end{equation}
Thus $a$ varies freely and $j=0$. The horizon term vanishes since both $F$ and $P$ vanish there. Any source-free marginal solution has $\mathcal I_d=0$. For $u_Q\leq1$ the form is strictly positive on every nonzero profile, excluding either onset.

To locate the first zero of the light scalar form, let $Y(h)=1$ and
\begin{equation}
 Y'=-\frac{3P}{2F}Y .
 \label{eq:ord-trial}
\end{equation}
This positive function is regular at the horizon and has the source-free asymptotics $Y=Y_\infty\rho^{-3/2}[1+O(\rho^{-2})]$. Writing $Z=Yv$ and $x=h/\rho$ reduces~\eqref{eq:ord-form} to a Sturm--Liouville form on $0\leq x\leq1$. The coefficient of $(\partial_x v)^2$ is $\rho^3 F Y^2 x^2/h$. It is positive at $x=0$ and vanishes linearly at $x=1$. The potential is bounded. Near $x=1$ the change of variable $s=\sqrt{1-x}$ gives a regular radial problem on a disk. With regularity at the origin and $\partial_x v(0)=0$ at the AdS boundary, the spectrum in the measure $\dd x$ is discrete. The lowest eigenvalue varies continuously along the nonextremal family. Its zero gives a nodeless marginal mode. A negative trial value therefore guarantees a crossing between that radius and the region $u_Q\leq1$.

At $K_B=0$, i.e., $u_Q=1+h^2$ (see eq.~\eqref{eq:th-kb}), the square in~\eqref{eq:ord-form} vanishes on $Y$. Since $h^2(\rho^2-h^2)Y^2$ vanishes at both endpoints, we can subtract its derivative from the integrand of $\tfrac49\mathcal I_{3/2}[Y]$. Using~\eqref{eq:ord-trial} gives
\begin{equation}
 \frac49\mathcal I_{3/2}[Y]
 =-\int_h^\infty\!\dd\rho\,\frac{\rho^3 z}{G}
        \left[h^2+2(1-z)\right]Y^2<0 .
 \label{eq:ord-baryon}
\end{equation}
At fixed charge the locus $u_Q=1+h^2$ is reached before extremality, where $u_Q=1+2h^2$. The light scalar onset therefore satisfies~\eqref{eq:light-order}. By~\eqref{eq:bound} baryonic charge clumping is excluded at and above this onset radius.

To compare the two scalar thresholds, let $f$ be the positive nodeless solution of~\eqref{eq:ord-scalar} at $d=3$ and $h=h_{\rm sc}$. Its equation implies $(\rho^3 Ff')'<0$, so $f'<0$ outside the horizon. We define
\begin{equation}
 A=\rho^3(Ff'+3Pf),\qquad
 A'-\frac{3P}{F}A=9\rho^3\mathcal B f .
 \label{eq:ord-A}
\end{equation}
Horizon regularity gives $A(h)=0$. At infinity $f=f_\infty\rho^{-3}+O(\rho^{-5})$, so $A=O(\rho^{-1})$. Since $1<u_Q<1+2h^2$, the numerator of $\mathcal B$ decreases from a positive value at the horizon to a negative value at infinity. Hence $(Y^2 A)'=9\rho^3Y^2\mathcal B f$ changes sign once, from positive to negative. As $Y^2 A$ vanishes at both ends, $A>0$ in the interior.

The function $\sqrt f$ is regular and has the source-free falloff~\eqref{eq:light-uv}. Using it as a trial function in~\eqref{eq:ord-form} and applying~\eqref{eq:ord-A} gives
\begin{equation}
 4\mathcal I_{3/2}[\sqrt f]
 =\int_h^\infty\!\dd\rho\,\left(A'+A\,\frac{f'}{f}\right)
 =\int_h^\infty\!\dd\rho\, A\,\frac{f'}{f}<0 .
 \label{eq:ord-singlet}
\end{equation}
The first marginal radius of the light scalar thus satisfies $h_{3/2}>h_{\rm sc}$, even in the small black hole regime where the two thresholds approach one another.

We can also establish that both scalar instabilities persist as the black hole approaches extremality. At fixed nonzero $q$, we set $s=\rho/h$ and hold the radial profile $Z(s)$ fixed. For either $d=3/2$ or $d=3$, we repeat the argument of appendix~\ref{app:chiral-checks} with $d^2q^2$ in place of $9Q^2$ in the electric term. In the last line of~\eqref{eq:sc-square} we replace $3Z/s$ by $dZ/s$ and $9/s^4$ by $d^2/s^4$. Equation~\eqref{eq:ord-form} already includes the surface term for the alternative quantization. We obtain
\begin{equation}
 \frac{\partial}{\partial h}\left(\frac{\mathcal I_d[Z]}{h^2}\right)
 \geq 2hd^2\int_1^\infty\frac{\dd s}{s}\,|Z|^2>0
 \label{eq:ord-monotone}
\end{equation}
for every nonzero source-free profile, with absolute squares in~\eqref{eq:ord-form} for complex $Z$.

The conserved flux argument of appendix~\ref{app:chiral-checks} requires $w_\chi=0$ at any real-frequency crossing. Let $f(s)$ be the corresponding real marginal solution, normalized by $f(1)=1$. In~\eqref{eq:light} and~\eqref{eq:three} the frequency enters through $w-dq/\rho^2=w_\chi+dq(1-s^{-2})/h^2$. Differentiating the fluctuation equation along the quasinormal mode branch at fixed $q$, multiplying by $f$ and integrating by parts, we find at synchronization
\begin{equation}
 \left(ih+2dq\int_1^\infty\!\dd s\,\frac{s(s^2-1)f^2}{F(hs)}\right)
 \frac{\dd w_\chi}{\dd h}
 =\frac{\partial}{\partial h}\left(\frac{\mathcal I_d[f]}{h^2}\right).
 \label{eq:ord-crossing}
\end{equation}
The term $ih$ comes from differentiating the ingoing factor $(s-1)^{-iw_\chi/F'(h)}$ at the horizon. By~\eqref{eq:ord-monotone}, $\dd\,\im w/\dd h<0$ at every marginal radius.

For $\im w>0$ we proceed as in~\eqref{eq:angular-growth} and obtain
\[
 \mathcal I_d[Z]=-|w_\chi|^2\int_h^\infty\!\dd\rho\,\frac{\rho^3}{F}|Z|^2<0 .
\]
By~\eqref{eq:ord-B}, $F\mathcal B=(1-z)[1-u_Q+h^2z(1+z)]$. Thus~\eqref{eq:ord-form} requires $u_Q>1$ and gives
\begin{equation}
 |w_\chi|^2\leq d^2(u_Q-1) .
 \label{eq:ord-freq}
\end{equation}
Thus growing modes cannot escape to infinite frequency at any nonextremal radius. For $T>0$ the source coefficient of the ingoing solution with unit horizon amplitude is analytic in $w_\chi$ on and above the real axis and varies continuously with $h$. The number of its zeroes in the upper half-plane can therefore change only at a real-frequency crossing. By~\eqref{eq:ord-crossing} every such crossing is towards instability as $h$ decreases. Once either scalar instability sets in, it persists down to arbitrarily small positive temperatures.

\FloatBarrier
\bibliographystyle{JHEP}
\linespread{1.00}
\bibliography{references_v12}
\end{document}